\documentclass[prxquantum,twocolumn,aps,superscriptaddress,notitlepage,floatfix,10pt]{revtex4-2}
\usepackage{amsmath,mathtools,amsthm,amssymb,pifont}
\usepackage[utf8]{inputenc}
\usepackage[american]{babel}
\usepackage{graphicx,xcolor,bbold}
\usepackage{MnSymbol}
\usepackage[colorlinks,
bookmarksopen,
bookmarksnumbered,
citecolor=teal,
linkcolor=teal,
urlcolor=teal]{hyperref}
\usepackage{orcidlink} % [C-29Nov 2] ORCID icon next to the author names
\usepackage{braket}
\usepackage{enumitem}
\usepackage{subfigure}

\newcommand{\tr}{\mathrm{tr}}
\newcommand{\E}{\mathbb{E}}
\newcommand{\Var}{\mathrm{Var}}
\newcommand{\Pdiag}{\mathcal{P}_{\mathrm{diag}}}
\newcommand{\Poff}{\mathcal{P}_{\mathrm{off}}}
\newcommand{\Lcal}{\mathcal{L}}
\newcommand{\Dcal}{\mathcal{D}}
\newcommand{\Vet}{\nu_{\mathrm{et}}}     % equal-time contribution to Var(S)
\newcommand{\Vcorr}{\nu_{\mathrm{corr}}} % correlation contribution to Var(S)

\newcommand{\pheading}[1]{\textbf{#1.}---}

\newcommand{\revc}[1]{#1} % [C-29Nov 3] red marks removed for the arXiv version; was \textcolor{red}{#1}
\newcommand{\revt}[1]{#1} % [C-27Nov 7c] color removed; was \textcolor{teal}{#1} (changes of 25 Nov, changes following the comments of 16 Nov)

\begin{document}

\date{\today}

% previous title: Hydrodynamics of quantum measurements
\title{Hydrodynamics of measurement records}

\author{Sreemayee Aditya~\orcidlink{0000-0002-0412-7944}}
\thanks{These authors contributed equally to this work.}
\email{asreemay@uni-koeln.de}
\affiliation{Institut f\"ur Theoretische Physik, Universit\"at zu K\"oln,
             Z\"ulpicher Stra\ss e 77a, 50937 K\"oln, Germany}

\author{Karim Chahine~\orcidlink{0000-0002-2374-2600}}
\thanks{These authors contributed equally to this work.}
\affiliation{Institut f\"ur Theoretische Physik, Universit\"at zu K\"oln,
             Z\"ulpicher Stra\ss e 77a, 50937 K\"oln, Germany}

\author{Michael Buchhold~\orcidlink{0000-0001-5194-9388}}
\affiliation{Universit\"at Innsbruck, Institut f\"ur Theoretische Physik,
             Technikerstra\ss e 21a, 6020 Innsbruck, Austria}

\begin{abstract}
Monitored quantum many-body dynamics generate measurement records that, unlike the entanglement of single trajectories, are accessible without postselection. While the trajectory-averaged state retains no information on the outcomes, every moment of the record is given exactly by correlation functions of the averaged dynamics. We show that, beyond a coherence length set by the measurement rate, the measurements dephase the coherent dynamics into an emergent classical stochastic process, and that the record realizes the full counting statistics of this process. A conserved charge plays a special role: its slow hydrodynamic modes dominate the record, whose variance grows with the system size $L$ as $L^{z+1}$  and obeys a universal scaling form fixed by the dynamical exponent $z$. Quantum coherence renormalizes the transport coefficient but leaves z unchanged. For U(1)-symmetric random circuits, the mapping onto the classical process is exact, and the record is diffusive at every measurement rate. For interacting chains at finite measurement strength, monitoring erases the ballistic and the superdiffusive transport of the XXZ chain, which becomes diffusive for all anisotropies, but preserves the subdiffusion of the kinetically constrained Fredkin chain. Measurement feedback, in turn, creates superdiffusion with Kardar-Parisi-Zhang scaling. Our results give a unified picture of transport in monitored quantum matter and establish measurement records as a postselection-free probe of its universality classes, at a statistical cost that does not grow with the system size.
\end{abstract}

\maketitle

%%%%%%%%%%%%%%%%%%%%%%%%%%%%%%%%%%%%%%%%%%%%%%%%%%%%%%%%%%%%%%%%%%%%%%%%%%%
\section{Introduction}
\label{sec:intro}
%%%%%%%%%%%%%%%%%%%%%%%%%%%%%%%%%%%%%%%%%%%%%%%%%%%%%%%%%%%%%%%%%%%%%%%%%%%

Monitored quantum many-body systems, in which unitary evolution is
interleaved with local measurements, have become a new arena for
nonequilibrium quantum
matter~\cite{Fisher2023,Li2018,Skinner2019,Gullans2020,Cao2019,Buchhold2021,LeGal2024,Sieberer2025}.
Their phenomena range from measurement-based state
preparation~\cite{Doerstel2026,Feldmeier2026,Sierant2023,Klocke2024}
to phases and critical behavior that exist only in individual quantum
trajectories: the measurement-induced entanglement
transition~\cite{Li2018,Skinner2019,Gullans2020,Alberton2021,Buchhold2021,Mueller2022,Chahine2025},
charge sharpening in symmetric
circuits~\cite{Agrawal2022,Barratt2022}, and measurement-altered
criticality~\cite{Murciano2023,Naus2025,Khanna2026}. Mid-circuit readout on
trapped-ion and superconducting
platforms~\cite{Noel2022,Koh2023,GoogleMIPT2023} has brought these
phenomena within experimental reach.
% SA-note: extend citation groups.

The trajectory-level phenomena, however, are encoded in quantities that
are nonlinear in the conditional state of a single trajectory, such as
entanglement entropies. Measuring them requires repeating the same
string of measurement outcomes, whose probability is exponentially small
in system size and depth, whereas averaging over trajectories yields a
state that retains no information about the outcomes. Existing
workarounds replace postselection by classical
post-processing~\cite{GoogleMIPT2023,Gullans2020b,Dehghani2023,Huang2020,Li2023,Garratt2024,McGinley2024},
which in general requires a classical simulation of every trajectory,
or exploit a space-time duality~\cite{Ippoliti2021}.
This postselection problem~\cite{Passarelli2024} confines experiments to small systems and leaves a basic question open: which universal properties of monitored dynamics can be measured at a cost that does not grow exponentially with system size?

\begin{figure}[t!]
\centering
% [C-27Nov 7a] TODO in the figure file: the label of panel (b) reads "XX, XXZ, Fredkin, weak (tau), optional feedback";
% the text says free fermions, and the feedback protocol has no Hamiltonian step.
\includegraphics[width=\columnwidth]{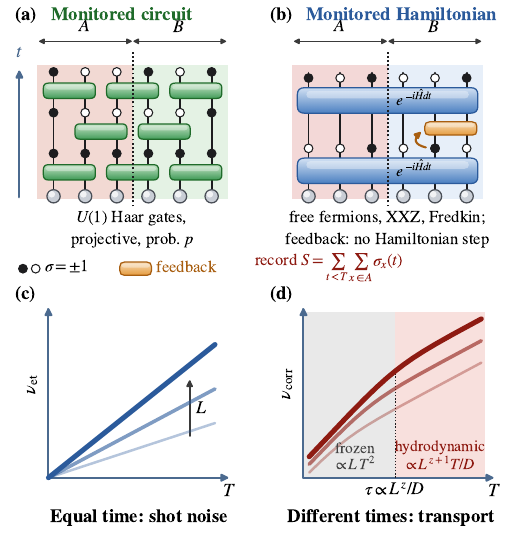}\\[4pt]
{\footnotesize
\begin{tabular*}{\columnwidth}{@{\extracolsep{\fill}}llll}
\multicolumn{4}{@{}l}{\normalsize\textbf{(e)}}\\[1pt]
\hline\hline
Model & Unmonitored & Record & \rule{0pt}{2.4ex}\\
\hline
Free fermions & ballistic, $z=1$ & $z=2$ & erased\rule{0pt}{2.4ex}\\
% [C-27Nov 14] was: "KPZ, $z=3/2$"
XXZ chain, $J_z=J_{xy}$ & \revc{$z=3/2$} & $z=2$ & erased\\
Fredkin chain & $z\ge5/2$ & $z\ge5/2$ & preserved\\
Free fermions, feedback & no bare dynamics & $z=3/2$ & created\\
\hline\hline
\end{tabular*}}
\caption{%
  \textbf{Measurement records as probes of transport.}
  (a)~Monitored circuit: brickwork layers of $U(1)$-symmetric
  Haar-random gates alternate with projective measurements of the local
  charge, performed at each site with probability $p$.
  (b)~Monitored Hamiltonian: the evolution $e^{-i\hat H\,dt}$ of the free fermion,
  XXZ, and Fredkin chains alternates with \revt{measurements of strength
  $\tau$; with feedback, an outcome-conditioned hopping gate (orange)
  replaces the Hamiltonian evolution.} Filled and open dots denote the outcomes $\sigma=\pm1$. The
  record $S$ is the sum of all outcomes in the window $A$ (red shading)
  over $T$ time steps.
  (c)~Pairs of outcomes at equal times give the equal-time contribution
  $\Vet\propto LT$, which contains the shot noise of the measurements.
  (d)~Pairs of outcomes at different times give the correlation
  contribution $\Vcorr$, which crosses over from $\Vcorr\propto LT^2$,
  where the charge in the window is frozen, to the hydrodynamic scaling
  $\Vcorr\propto L^{z+1}T/D$ at $T\sim L^z/D$. Darker curves correspond to
  larger system sizes $L$.
  (e)~Dynamical exponent $z$ of the unmonitored dynamics and
  predicted for the record, which enters the scaling
  $\Vcorr\propto L^{z+1}T$.
  Monitoring erases the ballistic and superdiffusive transport of the free fermion
  and XXZ chains, preserves the subdiffusion of the Fredkin chain, and,
  combined with feedback, creates superdiffusion with KPZ scaling.
}
\label{fig:schematic}
\end{figure}
A natural candidate is the measurement record itself. It is produced in every trajectory, yet often discarded. Every moment of the record is linear in the trajectory-averaged state and can be sampled from independent trajectories without postselection. The averaged state is featureless, but the record is not: its moments are multi-time correlation functions of the measured operator in the averaged dynamics. The record thus gives access to the dynamics of a monitored system at no additional cost.

Here, we develop the theory of the measurement record in monitored many-body dynamics and identify its universal content. The theory covers projective and weak measurements, performed at fixed or at random times; the counting of quantum jumps~\cite{Garrahan2010,Landi2024, Yamamoto2025} is the limit of measurements at random times. The measurements single out a basis, in which they dephase the state. Coherences between the configurations of this basis are generated by the unitary dynamics and decay on a time $\tau_{\rm coh}\sim1/\gamma$, set by the measurement rate $\gamma$, such that only the populations survive on longer times. Their dynamics is an emergent classical stochastic process, and the record realizes its full counting statistics~\cite{Levitov1993,Esposito2009}. Quantum coherence enters only through the rates of this process. A conserved charge plays a special role. If the measurements read out its local density, as shown schematically in Figs.~\ref{fig:schematic}(a) and~\ref{fig:schematic}(b), the slow modes of the classical process are the hydrodynamic modes of the charge, and its large-scale behavior is fluctuating hydrodynamics with dynamical exponent $z$~\cite{Spohn2014,Bertini2015,Derrida2007}. The record then carries the information that, in unmonitored systems, requires a fresh preparation for every snapshot and has been used to identify transport universality classes on superconducting processors~\cite{Rosenberg2024} and in quantum gas microscopes~\cite{Wei2022}. Coherence renormalizes the transport coefficient $D$, but leaves $z$ unchanged beyond the coherence length $\ell_{\rm coh}$, the distance over which charge moves before decohering.

This structure is directly visible in the statistics of the record. The variance of the charge $S$ recorded in one half of a chain of $L$ sites over a time $T$ separates into an exactly known equal-time term and a universal hydrodynamic term, as shown schematically in Figs.~\ref{fig:schematic}(c-d),
\begin{equation}
  \Var(S)\simeq c_{\rm shot}\,LT
  +c_{\rm hydro}\,L^{z+1}T\,\Phi\!\left(DT/L^z\right),
  \label{eq:main_intro}
\end{equation}
where $\Phi$ is a universal scaling function that approaches a constant for $T\gg L^z/D$. The hydrodynamic term then grows as $L^{z+1}T$. It is the product of the static fluctuations of the charge, $\propto L$, and their relaxation time, $\propto L^z/D$, and it exists only because the charge is conserved. Its exponent determines $z$, and its amplitude, $c_{\rm hydro}\propto 1/D$, the transport coefficient. Beyond the variance, for Gaussian hydrodynamics, the $m$th cumulant
scales as $\kappa_m\sim L^{z(m-1)+1}T$. The higher cumulants thereby test whether the hydrodynamic fluctuations are Gaussian: a non-Gaussian transport class shows up as a faster growth with the system size.

We establish these results by combining Liouvillian perturbation theory and a linked-cluster expansion of the cumulants with numerical simulations of quantum trajectories in four complementary setups: $U(1)$-symmetric random circuits with projective measurements, free fermions under strong measurements with and without feedback, the weakly monitored XXZ chain, and the weakly monitored Fredkin chain, whose kinetic constraints lead to subdiffusion~\cite{Singh2021,McCarthy2025}. For the $U(1)$ circuits, the averaged dynamics is exactly a symmetric exclusion process, such that the record is diffusive, $z=2$, at every measurement rate. The variance grows as $L^{3}T$, with an amplitude $c_{\rm hydro}$ that follows exactly and agrees with the simulations, and the fourth cumulant grows as $L^{7}T$, with the exponent of Gaussian hydrodynamics and the amplitude of macroscopic fluctuation theory. For the chains, monitoring has two distinct effects on transport, and feedback adds a third, as summarized in Fig.~\ref{fig:schematic}(e). First, monitoring erases the ballistic transport of free fermions and the ballistic and superdiffusive transport of the XXZ chain, which become diffusive, $z=2$, for all anisotropies. Second, it preserves the subdiffusion of the Fredkin chain, whose kinetic constraints survive the monitoring, with a record consistent with $z\ge5/2$~\cite{McCarthy2025}. Third, measurements combined with outcome-conditioned hopping gates create superdiffusion, consistent with the Kardar-Parisi-Zhang (KPZ) scaling form~\cite{KPZ1986}, $z=3/2$, for which $\Var(S)\sim L^{5/2}T$. For the XXZ chain, the transport coefficient extracted from the record agrees with the prediction of the emergent rate equation without free parameters for strong and intermediate measurements (Table~\ref{tab:D}), and it decreases with the measurement strength, the quantum Zeno effect. Taken together, our results establish the measurement record as a postselection-free probe of transport universality in monitored quantum dynamics.

Section~\ref{sec:setup} introduces the monitored dynamics and its
trajectory average. Section~\ref{sec:moments} shows that the moments
of the record are correlation functions of the averaged dynamics.
Section~\ref{sec:liouvillian} develops the Liouvillian perturbation
theory for the coherent dynamics between measurements, which
decomposes the record correlator into a classical contribution, given
by an effective classical rate equation, and a quantum correction.
Section~\ref{sec:variance} decomposes the record variance into
equal-time and correlation contributions and derives the spectral representation and the universal scaling form of the latter. Section~\ref{sec:cumulants} analyzes the higher cumulants in a linked-cluster expansion, and Sec.~\ref{sec:results} examines the predictions in the four setups. Section~\ref{sec:discussion} concludes with experimental implementations and open directions. Technical derivations are collected in the Appendices.

%%%%%%%%%%%%%%%%%%%%%%%%%%%%%%%%%%%%%%%%%%%%%%%%%%%%%%%%%%%%%%%%%%%%%%%%%%%
\section{Monitored dynamics and trajectory average}
\label{sec:setup}
%%%%%%%%%%%%%%%%%%%%%%%%%%%%%%%%%%%%%%%%%%%%%%%%%%%%%%%%%%%%%%%%%%%%%%%%%%%

We first define the monitored dynamics and its average over quantum
trajectories, the central object of the following sections. We consider
a quantum many-body system on a lattice of $L$ sites. Its dynamics
combines unitary evolution, generated either by two-site gates or by a
Hamiltonian $\hat H$, with local projective measurements at random
space-time points; weak measurements are discussed in
Sec.~\ref{sec:weak}. A quantum trajectory $\ket{\psi(t)}$ is specified
by the stochastic sequence of measurement events
$\{(\ell_1,\sigma_1),(\ell_2,\sigma_2),\dots,(\ell_M,\sigma_M)\}$, where
$\ell_\alpha$ is the randomly chosen site and $\sigma_\alpha$ the random
outcome of the $\alpha$th measurement. We call this classical string the
\emph{measurement record}.

% [C-27Nov 8] >>> paragraph rewritten: general setup first, conserved charge as the case studied from here on
The measured operators $\hat O_\ell$ are local and Hermitian with
$\hat O_\ell^2=\mathbb 1$, so that the outcomes are $\sigma=\pm1$; any
measurement with two outcomes is of this form. The operators at
different sites commute, and their common eigenstates form a basis, the
measurement basis. A projective measurement of $\hat O_\ell$
is described by the Kraus operators
\begin{equation}
  \hat K_{\sigma,\ell}=\tfrac12\big(\mathbb 1+\sigma\hat O_\ell\big),
  \qquad
  \sum_\sigma\hat K_{\sigma,\ell}^2=\mathbb 1 .
  \label{eq:Kraus_projective}
\end{equation}
They are projectors,
$\hat K_{\sigma,\ell}=\hat K_{\sigma,\ell}^\dagger=\hat K_{\sigma,\ell}^2$,
and their completeness ensures that the Born probabilities of the two
outcomes sum to one. The unitary dynamics does not commute with the
measured operators, $[\hat H,\hat O_\ell]\neq0$, and thereby changes the
configuration in the measurement basis.

The general relations of this work require no more than this setup: the
record correlator of Sec.~\ref{sec:moments}, the classical rate equation,
Eq.~\eqref{eq:classical_ME}, and the decompositions of the cumulants,
Eqs.~\eqref{eq:VarS_final} and~\eqref{eq:linked_general}, hold without a
conservation law. A conserved charge plays a special role, and it is the
case that we study in the following. The measured operators are then the
local densities of the charge, $\hat O_\ell=2\hat n_\ell-1$, and both the
unitary dynamics (for circuits, every gate) and the measurements conserve
the total charge $\hat Q=\sum_\ell\hat n_\ell$,
\begin{equation}
  [\hat H,\hat Q]=0,\qquad[\hat K_{\sigma,\ell},\hat Q]=0.
  \label{eq:strong_U1}
\end{equation}
The noncommutativity $[\hat H,\hat O_\ell]\neq0$ then moves charge
between sites and generates transport. All models of
Sec.~\ref{sec:results} are of this form.

% [C-27Nov 8] <<<

To describe the ensemble of trajectories, we discretize time into $N$
steps of duration $\delta t$ and measure a given site in each step with
probability $p=1-e^{-\gamma\,\delta t}$, where $\gamma$ is the
measurement rate. The number $M$ of measurements of this site in $N$
steps is then binomially distributed,
$P_M=\binom{N}{M}p^M(1-p)^{N-M}$. For a given sequence of $M$
measurements with outcomes $\sigma_1,\dots,\sigma_M$, the Born
probability of the record is
\begin{equation}
  P_B(\sigma_1,\dots,\sigma_M)
  =\big\|\hat K_{\sigma_M}\hat U_M\cdots\hat K_{\sigma_1}\hat U_1\ket{\psi_0}\big\|^2,
  \label{eq:Born}
\end{equation}
where $\hat U_\alpha$ is the unitary evolution between measurements
$\alpha-1$ and $\alpha$, and
$\hat K_{\sigma_\alpha}\equiv\hat K_{\sigma_\alpha,\ell_\alpha}$. The
corresponding normalized state is
$\ket{\psi(\sigma_1,\dots,\sigma_M)}=P_B^{-1/2}\,\hat K_{\sigma_M}\hat U_M\cdots
\hat K_{\sigma_1}\hat U_1\ket{\psi_0}$. Averaging over all realizations,
i.e., summing over $M=0,\dots,N$ and over all outcomes weighted by their
Born probabilities, yields
\begin{align}
  \hat\rho
  &=\sum_{M=0}^NP_M\sum_{\{\sigma_\alpha\}}P_B(\{\sigma_\alpha\})\,
    \ket{\psi(\{\sigma_\alpha\})}\!\bra{\psi(\{\sigma_\alpha\})}\nonumber\\
  &=\sum_{M=0}^NP_M\sum_{\{\sigma_\alpha\}}
    \hat K_{\sigma_M}\hat U_M\cdots\hat K_{\sigma_1}\hat U_1\,\hat\rho_0\nonumber\\
  &\qquad\times\hat U_1^\dagger\hat K_{\sigma_1}\cdots\hat U_M^\dagger\hat K_{\sigma_M},
  \label{eq:rho_ensemble}
\end{align}
with $\hat\rho_0=\ket{\psi_0}\!\bra{\psi_0}$. In the second line, the
Born probabilities cancel the normalization of the conditional states.
The averaged state $\hat\rho$ is therefore linear in $\hat\rho_0$, and it
is normalized because the Kraus operators are complete.

In continuous time, the averaged state obeys a simple equation of
motion. In the limit $N\to\infty$ at fixed $t_f=N\delta t$, the
measurement probability per step vanishes as $p\simeq\gamma t_f/N$, and
the binomial distribution becomes the Poisson distribution
$P_M=(\gamma t_f)^Me^{-\gamma t_f}/M!$. For a single measured site and a
short interval $t_f$, only $M=0$ and $M=1$ contribute to first order in
$t_f$, so that
\begin{align}
  \frac{\hat\rho(t+t_f)-\hat\rho(t)}{t_f}
  &=\frac{e^{-\gamma t_f}-1}{t_f}\,\hat\rho(t)\nonumber\\
  &\quad+\gamma e^{-\gamma t_f}\sum_\sigma\hat K_\sigma\hat\rho(t)\hat K_\sigma
  +\mathcal O(t_f).
\end{align}
Here we have omitted the unitary evolution, which contributes
additively at first order. Taking $t_f\to0$ and summing over the
independently measured sites yields the quantum master equation
\begin{equation}
  \partial_t\hat\rho=\Lcal\hat\rho
  =-i\big[\hat H,\hat\rho\big]
  +\gamma\sum_{\ell=1}^L\big(\Dcal_\ell(\hat\rho)-\hat\rho\big),
  \label{eq:QME}
\end{equation}
with the measurement channel
$\Dcal_\ell(\hat X)=\sum_\sigma\hat K_{\sigma,\ell}\hat X\hat K_{\sigma,\ell}$.
Equation~\eqref{eq:QME} is of Lindblad form with jump operators
$\hat K_{\sigma,\ell}$. For the projectors of
Eq.~\eqref{eq:Kraus_projective},
$\Dcal_\ell(\hat X)=\tfrac12(\hat X+\hat O_\ell\hat X\hat O_\ell)$:
$\Dcal_\ell$ removes all coherences between configurations that differ
at site $\ell$, while leaving their populations unchanged. For
gate-based circuits, the Hamiltonian term is replaced by the gate
layers, averaged over the random gates.

Three properties of Eq.~\eqref{eq:QME} are used throughout this work.
First, by Eq.~\eqref{eq:strong_U1}, the dynamics does not couple
different charge sectors. Second, the dynamics is unital: since the
Kraus operators are Hermitian and complete, the identity is invariant,
$\Lcal(\mathbb 1)=0$. Consequently, the uniform mixture
$\hat\rho_{\rm ss}=\hat\Pi_N/\tr\hat\Pi_N$ in the sector with $N$
particles, where $\hat\Pi_N$ projects onto this sector, is stationary;
it is diagonal in the measurement basis. Third, the averaged state is
insensitive to the measurement outcomes: Eq.~\eqref{eq:QME} describes an open
system subject to dephasing at rate $\gamma$, and quantities that are
nonlinear in the conditional state, such as the entanglement entropy,
are not contained in $\hat\rho$. In the following, we show that the
record nevertheless carries universal information, encoded in
correlation functions of the averaged dynamics.

%%%%%%%%%%%%%%%%%%%%%%%%%%%%%%%%%%%%%%%%%%%%%%%%%%%%%%%%%%%%%%%%%%%%%%%%%%%
\section{Two-time correlators of the measurement record}
\label{sec:moments}
%%%%%%%%%%%%%%%%%%%%%%%%%%%%%%%%%%%%%%%%%%%%%%%%%%%%%%%%%%%%%%%%%%%%%%%%%%%

The averaged state of Eq.~\eqref{eq:QME} is blind to the measurement
outcomes, but correlations between the outcomes are not. In this
section, we derive the two-time correlator of the record and show that
it is an exact correlation function of the averaged dynamics, which can
be sampled without postselection. Its decomposition into a classical
and a quantum contribution follows in Sec.~\ref{sec:liouvillian}.

\subsection{Ensemble average of the record}

Consider an observable $o(\{\sigma_\alpha\})$ of the measurement
outcomes. Its value is fixed in each trajectory, and its ensemble
average is
\begin{align}
  \E\big[o(\{\sigma_\alpha\})\big]
  &=\sum_{M=0}^NP_M\sum_{\{\sigma_\alpha\}}o(\{\sigma_\alpha\})\,P_B(\{\sigma_\alpha\}),
  \label{eq:meas_average}\\
  P_B(\{\sigma_\alpha\})
  &=\tr\!\Big[\hat K_{\sigma_M}\cdots\hat K_{\sigma_1}\hat\rho_0
  \hat K_{\sigma_1}\cdots\hat K_{\sigma_M}\Big],\nonumber
\end{align}
where, for brevity, we suppress the unitary evolution between the
measurements. Equation~\eqref{eq:meas_average} is linear in
$\hat\rho_0$: each trajectory of the experiment provides one sample of $o$,
and no postselection is required. To introduce time, we label each
outcome by the time step of its measurement, $\sigma_m\equiv\sigma(t_m)$,
and denote by $\hat\rho_{m-1}$ the averaged state immediately before
$t_m$. A given site is measured at a given time step with probability
$p$.

We start with the first moment, $o=\sigma_m$. The outcomes after $t_m$
drop out of Eq.~\eqref{eq:meas_average}: summing over
$\sigma_{m+1},\dots,\sigma_M$ and using the cyclicity of the trace
together with $\sum_\sigma\hat K_\sigma^2=\mathbb 1$ removes the
corresponding Kraus operators. The outcomes before $t_m$ build up
$\hat\rho_{m-1}$. Including the probability $p$ of a measurement at
$t_m$, we obtain
\begin{equation}
  \E(\sigma_m)
  =p\sum_{\sigma_m}\sigma_m\,\tr\!\big[\hat K_{\sigma_m}\hat\rho_{m-1}\hat K_{\sigma_m}\big]
  =p\,\tr\!\big[\hat O_{\ell_m}\hat\rho_{m-1}\big],
  \label{eq:first_moment}
\end{equation}
where we used $\hat K_\sigma^2=\hat K_\sigma$ and
$\sum_\sigma\sigma\hat K_{\sigma,\ell}=\hat O_\ell$. The first moment of
the record is thus the expectation value of the measured operator in
the averaged state.

For the two-time correlator, $o=\sigma_m\sigma_n$ with $t_m<t_n$, the
outcomes after $t_n$ and before $t_m$ are treated as above. The
outcomes between $t_m$ and $t_n$ enter Eq.~\eqref{eq:meas_average}
without weight, so that each of them acts on the state as the
measurement channel
$\sum_\sigma\hat K_{\sigma,\ell}\hat X\hat K_{\sigma,\ell}=\Dcal_\ell(\hat X)$.
Together with the unitary evolution, these maps form the averaged
channel from $t_m$ to $t_n$,
\begin{equation}
  \xi_{t_m,t_n}=e^{\Lcal(t_n-t_m)},
  \label{eq:xi_def}
\end{equation}
which includes all possible intermediate measurement events and is
generated by the Lindbladian of Eq.~\eqref{eq:QME}. In a circuit,
$\xi_{t_m,t_n}$ is the product of the averaged layers between $t_m$ and
$t_n$. The two-time correlator is then
\begin{align}
  \E(\sigma_m\sigma_n)
  &=p^2\sum_{\sigma_m,\sigma_n}\sigma_m\sigma_n\nonumber\\
  &\quad\times\tr\!\Big[\hat K_{\sigma_n}\,\xi_{t_m,t_n}\big(\hat K_{\sigma_m}\hat\rho_{m-1}\hat K_{\sigma_m}\big)\,\hat K_{\sigma_n}\Big],
  \label{eq:meas1}
\end{align}
where $p^2$ is the probability of measurements at both $t_m$ and $t_n$.
The sum over $\sigma_n$ is performed as for the first moment,
$\sum_{\sigma_n}\sigma_n\tr[\hat K_{\sigma_n}\hat Y\hat K_{\sigma_n}]=\tr[\hat O_{\ell_n}\hat Y]$,
and gives
\begin{equation}
  \E(\sigma_m\sigma_n)
  =p^2\,\tr\!\Big[\hat O_{\ell_n}\,\xi_{t_m,t_n}\big(\mathcal M_{\ell_m}(\hat\rho_{m-1})\big)\Big],
  \label{eq:meas2}
\end{equation}
with the outcome-weighted map
$\mathcal M_\ell(\hat X)=\sum_\sigma\sigma\,\hat K_{\sigma,\ell}\hat X\hat K_{\sigma,\ell}$.
Equation~\eqref{eq:meas2} has a transparent interpretation: the record
correlator is a two-time correlation function of the averaged dynamics.
The first measurement acts through the outcome-weighted map
$\mathcal M_{\ell_m}$, the state is then propagated by
$\xi_{t_m,t_n}$, and the second measurement is read out through
$\hat O_{\ell_n}$. In continuous time, $p^2$ is replaced by
$\gamma^2dt_m\,dt_n$. Higher moments follow in the same way, with one
outcome-weighted map per recorded outcome.
% SA-fix: answers KC's comment ("Shouldn't there be a K_{sigma_n}
% before xi?"): the K_{sigma_n} is present in Eq. (meas1) and yields
% O_{l_n} after the sum over sigma_n.

\subsection{Measurement back-action}

The outcome-weighted map $\mathcal M_{\ell_m}$ in Eq.~\eqref{eq:meas2}
contains both the readout of the measured operator and the back-action
of the measurement on the state. To separate the two, we use that for
any projector $\hat P=\hat P^\dagger=\hat P^2$ and any operator $\hat X$,
$[\hat P,[\hat P,\hat X]]=\hat P\hat X+\hat X\hat P-2\hat P\hat X\hat P$,
that is,
\begin{equation}
  \hat P\hat X\hat P
  =\tfrac12\{\hat P,\hat X\}-\tfrac12[\hat P,[\hat P,\hat X]] .
  \label{eq:projector_identity}
\end{equation}
With $\hat P\to\hat K_{\sigma_m}$ and $\hat X\to\hat\rho_{m-1}$, the
outcome-weighted map splits into
\begin{align}
  \mathcal M_{\ell_m}(\hat\rho_{m-1})
  &=\frac12\sum_{\sigma_m}\sigma_m\big\{\hat K_{\sigma_m},\hat\rho_{m-1}\big\}\nonumber\\
  &\quad-\frac12\sum_{\sigma_m}\sigma_m\big[\hat K_{\sigma_m},[\hat K_{\sigma_m},\hat\rho_{m-1}]\big].
  \label{eq:Kraus_split}
\end{align}
The first term equals $\tfrac12\{\hat O_{\ell_m},\hat\rho_{m-1}\}$. The
double commutator in the second term describes the back-action. Since
$[\hat K_{\sigma,\ell},\hat X]=\tfrac\sigma2[\hat O_\ell,\hat X]$, it is
\begin{equation}
  \big[\hat K_{\sigma,\ell},[\hat K_{\sigma,\ell},\hat X]\big]
  =\tfrac14\big[\hat O_\ell,[\hat O_\ell,\hat X]\big]
  =\hat X-\Dcal_\ell(\hat X),
  \label{eq:backaction}
\end{equation}
i.e., it removes the coherences of the measured site and is the same
for both outcomes. In the outcome-weighted sum of
Eq.~\eqref{eq:Kraus_split}, the back-action therefore cancels,
$\sum_\sigma\sigma(\hat X-\Dcal_\ell(\hat X))=0$, whereas in the
measurement channel it survives,
$\Dcal_\ell(\hat X)=\hat X-\tfrac12\sum_\sigma[\hat K_{\sigma,\ell},[\hat K_{\sigma,\ell},\hat X]]$.
The back-action thus enters the record correlator through every
intermediate measurement contained in $\xi_{t_m,t_n}$, but not as a
separate term at $t_m$.
% SA-fix: in draft.tex the second term of Eq. (Kraus_split) was
% identified as the quantum correction E_qu. Summed with weight sigma it
% vanishes identically for two-outcome measurements (KC comment). The
% quantum correction is defined below through the coherences generated
% between the measurements.
Moreover, $\hat O_\ell$ anticommutes with the coherences of site $\ell$,
$\{\hat O_\ell,\hat X-\Dcal_\ell(\hat X)\}=0$, so that
$\tfrac12\{\hat O_\ell,\hat X\}=\hat O_\ell\Dcal_\ell(\hat X)$. The
two-time correlator therefore takes the exact form
\begin{align}
  \E(\sigma_m\sigma_n)
  &=\frac{p^2}{2}\,\tr\!\Big[\hat O_{\ell_n}\,\xi_{t_m,t_n}
  \big(\hat O_{\ell_m}\hat\rho_{m-1}+\hat\rho_{m-1}\hat O_{\ell_m}\big)\Big]\nonumber\\
  &=p^2\,\tr\!\Big[\hat O_{\ell_n}\,\xi_{t_m,t_n}
  \big(\hat O_{\ell_m}\Dcal_{\ell_m}(\hat\rho_{m-1})\big)\Big],
  \label{eq:decomposition_raw}
\end{align}
valid for arbitrary unitary dynamics.

Equation~\eqref{eq:decomposition_raw} is the central result of this
section. It identifies the record correlator with the symmetrized
correlation function of the measured operator in the averaged
dynamics. The measurement at $t_m$ merely dephases the measured site,
so that all nontrivial dynamics resides in the propagator
$\xi_{t_m,t_n}$. During the interval $t_n-t_m$, the noncommutativity
$[\hat H,\hat O_\ell]\neq0$ creates coherences in the measurement basis,
while the back-action of the intermediate measurements destroys them.
Whether the record correlator is classical, i.e., given by a classical
rate equation for the measured configurations, is decided by the
competition between these two processes, which we analyze in
Sec.~\ref{sec:liouvillian}.

\subsection{Weak measurements}
\label{sec:weak}

So far, we have considered projective measurements. In the weakly
monitored chains of Sec.~\ref{sec:results}, as in many experimental
platforms, the measurements are weak, and
Eq.~\eqref{eq:decomposition_raw} extends to this case. We take the Kraus
operators
$\hat K_{\sigma,\ell}=(2\cosh\tau)^{-1/2}e^{\tau\sigma\hat O_\ell/2}$, where
$\tau\ge0$ is the measurement strength; the limit $\tau\to\infty$
recovers the projective case. Because $\hat O_\ell^2=\mathbb 1$,
$e^{\tau\sigma\hat O_\ell/2}=c+\sigma s\hat O_\ell$ with $c=\cosh\frac\tau2$
and $s=\sinh\frac\tau2$, and completeness,
$\sum_\sigma\hat K_{\sigma,\ell}^2=\mathbb 1$, follows from
$c^2+s^2=\cosh\tau$. Expanding
$(c+\sigma s\hat O)\hat X(c+\sigma s\hat O)=c^2\hat X+\sigma cs\{\hat O,\hat X\}+s^2\hat O\hat X\hat O$
and using $2cs=\sinh\tau$ and $2s^2=\cosh\tau-1$, we obtain for the
outcome-weighted map and the measurement channel
\begin{align}
  \mathcal M_\ell(\hat X)&=\tanh(\tau)\,\tfrac12\{\hat O_\ell,\hat X\},
  \label{eq:M_weak}\\
  \sum_\sigma\hat K_{\sigma,\ell}\hat X\hat K_{\sigma,\ell}
  &=\hat X-\big(1-\mathrm{sech}\,\tau\big)\big(\hat X-\Dcal_\ell(\hat X)\big).
  \label{eq:channel_weak}
\end{align}
A weak measurement therefore reduces the readout by a factor
$\tanh\tau$, Eq.~\eqref{eq:M_weak}, and only partially dephases the
measured site, Eq.~\eqref{eq:channel_weak}. In the master
equation~\eqref{eq:QME}, $\gamma$ is replaced by the dephasing rate
$\gamma_\phi=\gamma(1-\mathrm{sech}\,\tau)$, which reduces to
$\gamma_\phi\simeq\gamma\tau^2/2$ for $\tau\ll1$. All results below carry
over with $\gamma\to\gamma_\phi$ and an additional factor $\tanh^m\!\tau$
in the $m$-point function of the record, in particular $\tanh^2\!\tau$
in the two-time correlator.
% SA-fix: draft.tex Sec. XI used M_sigma = e^{tau sigma O} without
% normalization and a dephasing rate linear in tau; with normalized
% Kraus operators the rate is ~tau^2 for weak measurements.

%%%%%%%%%%%%%%%%%%%%%%%%%%%%%%%%%%%%%%%%%%%%%%%%%%%%%%%%%%%%%%%%%%%%%%%%%%%
\section{Liouvillian perturbation theory and classical--quantum decomposition}
\label{sec:liouvillian}
%%%%%%%%%%%%%%%%%%%%%%%%%%%%%%%%%%%%%%%%%%%%%%%%%%%%%%%%%%%%%%%%%%%%%%%%%%%

We now evaluate the propagator $\xi_{t_m,t_n}$ in
Eq.~\eqref{eq:decomposition_raw} in Liouvillian perturbation theory.
This splits the record correlator into a classical contribution, given
by an effective classical rate equation in the measurement basis, and a
quantum correction. We show that the quantum correction renormalizes
the transport coefficient, $D\to D+\delta D$, but leaves the dynamical
exponent $z$ unchanged, provided that the hydrodynamic time
$\tau_{\rm hydro}\sim L^z/D$ exceeds the coherence time
$\tau_{\rm coh}\sim1/\gamma$.

\subsection{Liouvillian decomposition}

The measurements single out a preferred basis, the eigenbasis of the
measured operators, in which the dynamics separates naturally into a
dephasing part and a hopping part. We denote by
$\ket{\boldsymbol\sigma}$, with $\boldsymbol\sigma=(\sigma_1,\dots,\sigma_L)$, the
common eigenstates of all measured operators,
$\hat O_\ell\ket{\boldsymbol\sigma}=\sigma_\ell\ket{\boldsymbol\sigma}$, and split the
Hamiltonian into a diagonal and an off-diagonal part in this basis,
$\hat H=\hat H_{\rm d}+\hat H_{\rm od}$, with
$\hat H_{\rm d}\ket{\boldsymbol\sigma}=E_{\boldsymbol\sigma}\ket{\boldsymbol\sigma}$. Only
$\hat H_{\rm od}$ fails to commute with the measured operators, and only
$\hat H_{\rm od}$ moves charge. Accordingly,
$\Lcal=\Lcal_0+\Lcal_{\rm pert}$, with
\begin{equation}
  \Lcal_0=-i[\hat H_{\rm d},\cdot\,]+\gamma\sum_\ell(\Dcal_\ell-1),\quad
  \Lcal_{\rm pert}=-i[\hat H_{\rm od},\cdot\,].
  \label{eq:L_split}
\end{equation}
Since $\Dcal_\ell\big(\ket{\boldsymbol\sigma}\!\bra{\boldsymbol\sigma'}\big)
=\delta_{\sigma_\ell\sigma'_\ell}\ket{\boldsymbol\sigma}\!\bra{\boldsymbol\sigma'}$,
$\Lcal_0$ is diagonal in the operator basis
$\ket{\boldsymbol\sigma}\!\bra{\boldsymbol\sigma'}$,
\begin{equation}
  \Lcal_0\ket{\boldsymbol\sigma}\!\bra{\boldsymbol\sigma'}
  =-\lambda_{\boldsymbol\sigma\boldsymbol\sigma'}\ket{\boldsymbol\sigma}\!\bra{\boldsymbol\sigma'},
  \label{eq:L0_spectrum}
\end{equation}
with
$\lambda_{\boldsymbol\sigma\boldsymbol\sigma'}
=\gamma\,d_{\boldsymbol\sigma\boldsymbol\sigma'}+i\big(E_{\boldsymbol\sigma}-E_{\boldsymbol\sigma'}\big)$,
where $d_{\boldsymbol\sigma\boldsymbol\sigma'}$ is the number of sites at which
$\boldsymbol\sigma$ and $\boldsymbol\sigma'$ differ. We introduce the projector
$\Pdiag=\prod_\ell\Dcal_\ell$ onto the diagonal operators
$\ket{\boldsymbol\sigma}\!\bra{\boldsymbol\sigma}$, whose weights
$p_{\boldsymbol\sigma}=\bra{\boldsymbol\sigma}\hat\rho\ket{\boldsymbol\sigma}$ are the
probabilities of the configurations, and its complement
$\Poff=1-\Pdiag$, which contains the coherences.
Equation~\eqref{eq:L0_spectrum} implies
\begin{equation}
  \Lcal_0\Pdiag=0,\quad
  \Pdiag\Lcal_{\rm pert}\Pdiag=0,\quad
  \|e^{\Poff\Lcal_0\Poff t}\|\le e^{-\gamma t}.
  \label{eq:L_props}
\end{equation}
The first relation states that measurements alone do not change the
probabilities, the second that the off-diagonal Hamiltonian cannot
connect two diagonal operators directly, and the third that every
coherence decays at least at rate $\gamma$, which defines the coherence
time $\tau_{\rm coh}\sim1/\gamma$. Transport therefore proceeds
exclusively through virtual coherences: $\Lcal_{\rm pert}$ turns a
probability into a coherence, which decays within $\tau_{\rm coh}$, and a
second action of $\Lcal_{\rm pert}$ turns it into a different
probability.
% SA-fix: draft.tex (TODO list) proposed L_0 = P_diag L P_diag with
% rates W = gamma |<sigma|K_sigma'|sigma'>|^2. Measurements alone do not
% change the configuration, L_0 P_diag = 0; the rates arise at second
% order in L_pert.

\subsection{Effective classical dynamics}

Equation~\eqref{eq:L_props} suggests eliminating the short-lived
coherences in favor of the probabilities. Projecting
$\partial_t\hat\rho=\Lcal\hat\rho$ onto the two sectors and using
Eq.~\eqref{eq:L_props}, we obtain
\begin{align}
  \partial_t\Pdiag\hat\rho&=\Pdiag\Lcal_{\rm pert}\Poff\hat\rho,
  \label{eq:eom_pop}\\
  \partial_t\Poff\hat\rho&=\Poff\Lcal\Poff\hat\rho+\Poff\Lcal_{\rm pert}\Pdiag\hat\rho .
  \label{eq:eom_coh}
\end{align}
Integrating Eq.~\eqref{eq:eom_coh} and inserting the result into
Eq.~\eqref{eq:eom_pop} yields the exact Nakajima--Zwanzig
equation~\cite{Nakajima1958,Zwanzig1960,Breuer2002} for the
probabilities,
\begin{align}
  \partial_t\Pdiag\hat\rho(t)
  &=\int_0^t\!dt'\,\mathcal K(t-t')\,\Pdiag\hat\rho(t')\nonumber\\
  &\quad+\Pdiag\Lcal_{\rm pert}\,G_{\rm coh}(t)\,\Poff\hat\rho(0),
  \label{eq:NZ}
\end{align}
with the memory kernel and the propagator of the coherences
\begin{align}
  \mathcal K(t)&=\Pdiag\Lcal_{\rm pert}\,G_{\rm coh}(t)\,\Lcal_{\rm pert}\Pdiag,\nonumber\\
  G_{\rm coh}(t)&=\Poff e^{\Poff\Lcal\Poff t}\Poff .
  \label{eq:Gcoh}
\end{align}
Since $G_{\rm coh}(t)$ decays on the scale $\tau_{\rm coh}$, the memory
kernel is short ranged in time. For $t\gg\tau_{\rm coh}$, we may therefore
replace $\Pdiag\hat\rho(t')\to\Pdiag\hat\rho(t)$ under the integral and
obtain the classical rate equation
\begin{align}
  \partial_tp_{\boldsymbol\sigma}
  &=\sum_{\boldsymbol\sigma'}\big(W_{\boldsymbol\sigma\boldsymbol\sigma'}p_{\boldsymbol\sigma'}
  -W_{\boldsymbol\sigma'\boldsymbol\sigma}p_{\boldsymbol\sigma}\big),
  \label{eq:classical_ME}\\
  W&=-\Pdiag\Lcal_{\rm pert}\big(\Poff\Lcal\Poff\big)^{-1}\Lcal_{\rm pert}\Pdiag ,
  \label{eq:W_general}
\end{align}
where the off-diagonal elements of the generator $W$ in
Eq.~\eqref{eq:W_general} are the transition rates
$W_{\boldsymbol\sigma\boldsymbol\sigma'}$ of Eq.~\eqref{eq:classical_ME}. To leading
order in $\Lcal_{\rm pert}$, $\Poff\Lcal\Poff\to\Poff\Lcal_0\Poff$,
whose inverse is diagonal with elements $-1/\lambda$. Acting with
$\Lcal_{\rm pert}$ on $\ket{\boldsymbol\sigma}\!\bra{\boldsymbol\sigma}$ creates the
coherences
$-iH_{\boldsymbol\sigma'\boldsymbol\sigma}\ket{\boldsymbol\sigma'}\!\bra{\boldsymbol\sigma}+{\rm h.c.}$,
with $H_{\boldsymbol\sigma'\boldsymbol\sigma}=\bra{\boldsymbol\sigma'}\hat H_{\rm od}\ket{\boldsymbol\sigma}$.
Dividing by $\lambda_{\boldsymbol\sigma'\boldsymbol\sigma}$ and applying
$\Pdiag\Lcal_{\rm pert}$ once more gives the transition rates
\begin{equation}
  W_{\boldsymbol\sigma'\boldsymbol\sigma}
  =2\big|H_{\boldsymbol\sigma'\boldsymbol\sigma}\big|^2\,\mathrm{Re}\,\frac{1}{\lambda_{\boldsymbol\sigma'\boldsymbol\sigma}}
  =\frac{2\big|H_{\boldsymbol\sigma'\boldsymbol\sigma}\big|^2\,\gamma d_{\boldsymbol\sigma'\boldsymbol\sigma}}
  {\gamma^2d_{\boldsymbol\sigma'\boldsymbol\sigma}^2+\big(E_{\boldsymbol\sigma'}-E_{\boldsymbol\sigma}\big)^2}.
  \label{eq:golden_rule}
\end{equation}
This is a Fermi golden rule in which energy conservation is broadened
by the dephasing of the intermediate coherence~\cite{Kessler2012}. The
rates are of order $|H_{\rm od}|^2/\gamma$, connect only configurations
coupled by $\hat H_{\rm od}$, and are symmetric,
$W_{\boldsymbol\sigma'\boldsymbol\sigma}=W_{\boldsymbol\sigma\boldsymbol\sigma'}$, so that the
uniform stationary state of Sec.~\ref{sec:setup} is recovered.

The rate equation~\eqref{eq:classical_ME} in turn determines the
transport of charge. Since every transition moves charge between
neighboring sites, the mean occupations
$\langle n_\ell\rangle=\sum_{\boldsymbol\sigma}n_\ell(\boldsymbol\sigma)\,p_{\boldsymbol\sigma}$,
with $n_\ell=(1+\sigma_\ell)/2$, obey the continuity equation
$\partial_t\langle n_\ell\rangle=\langle j_{\ell-1,\ell}\rangle-\langle j_{\ell,\ell+1}\rangle$,
where $j_{\ell,\ell+1}$ is the rate of moves $\ell\to\ell+1$ minus that of
the reverse moves. If all allowed moves occur at the same rate $w$, the
exclusion terms cancel,
$j_{\ell,\ell+1}=w\,n_\ell(1-n_{\ell+1})-w\,n_{\ell+1}(1-n_\ell)=w\,(n_\ell-n_{\ell+1})$,
and the occupations diffuse,
$\partial_t\langle n_\ell\rangle=w\big(\langle n_{\ell+1}\rangle+\langle n_{\ell-1}\rangle-2\langle n_\ell\rangle\big)$,
with transport coefficient $D^{(0)}=w\propto|H_{\rm od}|^2/\gamma$. For
hopping chains with dephasing, this reduction to a symmetric exclusion
process and the resulting diffusive relaxation are well
established~\cite{Eisler2011,Cai2013,Znidaric2015,Medvedyeva2016}. For
configuration-dependent rates, Fick's law
$\langle j\rangle=-D(\rho)\,\partial_x\rho$ holds on large scales, with
$D(\rho)$ given by a Green--Kubo formula~\cite{Spohn2014,Bertini2015}.
In general, $D$ and $z$ are defined through the relaxation rate of the
density mode of $W$ with wave number $k$,
\begin{equation}
  \omega_k\simeq D\,k^z,\qquad k\to0,
  \label{eq:omega_k}
\end{equation}
which sets the hydrodynamic time $\tau_{\rm hydro}=1/\omega_{\pi/L}\sim L^z/D$
in a system of size $L$.

The vanishing of $\omega_k$ for $k\to0$ is a direct consequence of charge
conservation: a density fluctuation of wavelength $1/k$ can relax only
by transporting charge over this distance. Which quantities are
conserved is decided by the measurements. The averaged dynamics
conserves only operators that commute with $\hat H$ and with all Kraus
operators. By Eq.~\eqref{eq:strong_U1}, this holds for $\hat Q$, but
neither for the energy, since the dephasing heats the system toward the
uniform mixture, nor for the additional conserved charges of an
integrable Hamiltonian. The rate equation thus describes a single
conserved density, for which symmetric local rates generically yield
diffusion, $z=2$. Other exponents require additional structure that
survives the dephasing, such as kinetic constraints or a drift
(Sec.~\ref{sec:results}).
% SA-note: checked while drafting: for single-particle hopping J
% (w = J^2/gamma), the slowest Lindblad rate agrees with
% 2w(1-cos(pi/L)) to 0.4% (gamma/J=5) and 0.03% (gamma/J=20), L=6.
% SA-note: verified while drafting against the exact Lindbladian
% spectrum (L=6, N=2,3, nearest-neighbor hopping with and without
% diagonal interactions): slowest rates agree to 0.5% for gamma/J=5 and
% 0.03% for gamma/J=20. Consider adding this check as an appendix.

\subsection{Classical--quantum decomposition}
\label{sec:decomposition}

We can now evaluate the record correlator,
Eq.~\eqref{eq:decomposition_raw}. In the stationary state,
$\hat\rho_{\rm ss}$, $\hat O_{\ell_m}\hat\rho_{\rm ss}$, and $\hat O_{\ell_n}$
are diagonal, so that only $\Pdiag\,\xi_{t_m,t_n}\Pdiag$ enters
Eq.~\eqref{eq:decomposition_raw}. Separating the classical propagator
$e^{W\Delta t}$, with $\Delta t=t_n-t_m$, we obtain
\begin{equation}
  \E(\sigma_m\sigma_n)=\E_{\rm cl}(\sigma_m\sigma_n)+\E_{\rm qu}(\sigma_m\sigma_n),
  \label{eq:decomposition}
\end{equation}
with
\begin{align}
  \E_{\rm cl}(\sigma_m\sigma_n)
  &=p^2\sum_{\boldsymbol\sigma,\boldsymbol\sigma'}\sigma'_{\ell_n}\big[e^{W\Delta t}\big]_{\boldsymbol\sigma'\boldsymbol\sigma}\sigma_{\ell_m}\,p_{\boldsymbol\sigma},
  \label{eq:classical_limit}\\
  \E_{\rm qu}(\sigma_m\sigma_n)
  &=p^2\,\tr\!\Big[\hat O_{\ell_n}\big(\Pdiag\,\xi_{t_m,t_n}\Pdiag-e^{W\Delta t}\big)
  \hat O_{\ell_m}\hat\rho_{\rm ss}\Big].
  \label{eq:Equ}
\end{align}
The classical contribution is the two-time correlator of the rate
equation~\eqref{eq:classical_ME}. The quantum correction stems from the
coherences that $\hat H_{\rm od}$ creates and the back-action destroys
between $t_m$ and $t_n$.
% [C-27Nov 9] >>> derivation of Eq. (slip) made explicit; the conservation law fixes the weight of the density modes
Its form follows from Eq.~\eqref{eq:NZ}. Since
$\hat O_{\ell_m}\hat\rho_{\rm ss}$ is diagonal, the second term of
Eq.~\eqref{eq:NZ} vanishes, and a Laplace transform gives
$\Pdiag\,\tilde\xi(s)\,\Pdiag=[s-\tilde{\mathcal K}(s)]^{-1}$. The coherences
decay at least at rate $\gamma$, so that the kernel
$\tilde{\mathcal K}(s)$ is analytic for $|s|<\gamma$, with
$\tilde{\mathcal K}(0)=W$, Eq.~\eqref{eq:W_general}. Expanding
$\tilde{\mathcal K}(s)\simeq W+s\,\tilde{\mathcal K}'(0)$ around the slow
poles, $|s|\ll\gamma$, gives
\begin{equation}
  \Pdiag\,\xi_{t_m,t_n}\Pdiag=\mathcal Z\,e^{W_{\rm eff}\Delta t}
  +\mathcal O\big(e^{-\Delta t/\tau_{\rm coh}}\big),
  \label{eq:slip}
\end{equation}
with $\mathcal Z=[1-\tilde{\mathcal K}'(0)]^{-1}=1+\mathcal O(|H_{\rm od}|^2/\gamma^2)$
and $W_{\rm eff}=W\mathcal Z$. The quantum correction therefore
consists of two parts: a transient, which is local in space and time
and adds only a term proportional to the window length to the
variance, like shot noise; and a renormalization of the weights and of
the relaxation rates of the slow modes. For the density modes, the
conservation law constrains both. The density at $k=0$ is the conserved
charge, which has no transient. The weight of a density mode and its
relaxation rate $\omega_k$ are therefore those of $W$,
Eq.~\eqref{eq:W_general}, up to corrections of relative order
$\omega_k\tau_{\rm coh}$, which vanish for $k\to0$: the amplitude of the
hydrodynamic contribution to the record is not renormalized.
% [C-27Nov 10] added: exact statement for the time-integrated correlator
Integrated over $\Delta t$, the transient and the renormalized weights
combine exactly,
$\int_0^\infty d\Delta t\,\Pdiag\,\xi_{t_m,t_m+\Delta t}\Pdiag=-W^{-1}$ on the
complement of the stationary state. The time-integrated record
correlator, which determines the variance of long records
(Sec.~\ref{sec:variance}), is therefore given exactly by $W$. The
transport coefficient is renormalized by the terms of $W$ beyond the
leading-order rates of Eq.~\eqref{eq:golden_rule},
\begin{equation}
  D=D^{(0)}+\delta D,\quad
  D^{(0)}\propto\frac{|H_{\rm od}|^2}{\gamma},\quad
  \frac{\delta D}{D^{(0)}}=\mathcal O\Big(\frac{|H_{\rm od}|^2}{\gamma^2}\Big).
  \label{eq:deltaD}
\end{equation}
Here $D^{(0)}$, the transport coefficient of the rates of
Eq.~\eqref{eq:golden_rule}, decreases with $\gamma$ (quantum Zeno
effect), and $\delta D$ is the corresponding shift of $\omega_k$ in
Eq.~\eqref{eq:omega_k}. Since $W$ is local and charge conserving at
every order in $\Lcal_{\rm pert}$, the renormalization changes
$D$ but not $z$.
% [C-27Nov 9] <<<
Hence, $\E_{\rm cl}$ fixes the universal exponents of
the record, while $\E_{\rm qu}$ enters only the nonuniversal
coefficients. This requires $\tau_{\rm hydro}\sim L^z/D\gg\tau_{\rm coh}$,
i.e.,
\begin{equation}
  % [C-27Nov 11] was: \equiv
  L^z\gg\ell_{\rm coh}^z\sim D\,\tau_{\rm coh},
  \label{eq:Lcoh}
\end{equation}
where $\ell_{\rm coh}$ is the distance over which charge moves before its
coherence is destroyed. Below $\ell_{\rm coh}$, transport is coherent.
% SA-fix: draft.tex (TODO list) related the breakdown of the expansion
% to the measurement-induced phase transition. Record moments are linear
% in rho and do not detect the MIPT; the breakdown is controlled by
% L versus ell_coh, Eq. (Lcoh). Please check.

An important special case are $U(1)$ Haar-random circuits, for which
the quantum correction vanishes identically, $\E_{\rm qu}=0$. Each gate
enters the averaged dynamics only through its average,
$\overline{\hat U\hat X\hat U^\dagger}=\sum_{Q}\tr(\hat\Pi_Q\hat X)\,\hat\Pi_Q/\tr\hat\Pi_Q$,
where $\hat\Pi_Q$ projects onto the local charge $Q$ of the gate's two
sites; the output is diagonal. Thus $\Poff\,\xi\,\Pdiag=0$, and the
classical propagator is a brickwork symmetric exclusion process, which
swaps the occupations of each bond with probability $1/2$ per layer,
at every measurement rate.

%%%%%%%%%%%%%%%%%%%%%%%%%%%%%%%%%%%%%%%%%%%%%%%%%%%%%%%%%%%%%%%%%%%%%%%%%%%
\section{Counting statistics of the record: the second moment}
\label{sec:variance}
%%%%%%%%%%%%%%%%%%%%%%%%%%%%%%%%%%%%%%%%%%%%%%%%%%%%%%%%%%%%%%%%%%%%%%%%%%%

We now turn to the quantity that is directly accessible in experiments:
the total charge recorded in a space-time window. Its statistics are
the full counting statistics of the measurement record, analogous to
the counting statistics of transferred charge in mesoscopic
conductors~\cite{Levitov1993,Esposito2009} and of quantum jumps in open
systems~\cite{Garrahan2010,Landi2024}, and to the current
fluctuations of chains with dephasing~\cite{Znidaric2014,Ishiyama2025}. Here, however, the counted
quantity is the local density, sampled at random space-time points. We
show that the second moment splits into an exactly known local
contribution and a hydrodynamic contribution, which obeys a universal
scaling form in $u=DT/L^z$.

\subsection{Local and hydrodynamic contributions}
\label{sec:campbell}

In the protocol of Sec.~\ref{sec:setup}, each site is measured in each
time step with probability $p$, independently of all other sites, of
all other time steps, and of the state. With the Bernoulli variable
$b_{x,t}\in\{0,1\}$, $\E[b_{x,t}]=p$, the charge recorded on the first
$\ell$ sites during $T$ time steps is
\begin{equation}
  S=\sum_{t=0}^{T-1}Z(t),\qquad Z(t)=\sum_{x<\ell}b_{x,t}\,q_{x,t},
  \label{eq:S_def}
\end{equation}
where $q_{x,t}=\pm1$ is the outcome. Since the measurement pattern is
independent of the outcomes, and $b^2=b$, $q^2=1$, a single space-time
point contributes $\Var(bq)=p-p^2\bar q^2$, whereas two distinct points
contribute $\mathrm{Cov}(bq,b'q')=p^2C(x-x',t-t')$, where $C$ is the
connected correlator of the measured density,
Eqs.~\eqref{eq:decomposition_raw} and~\eqref{eq:decomposition}.
Grouping all pairs of points by their time steps gives the exact
decomposition
\begin{equation}
  \Var(S)=\Vet+\Vcorr,
  \label{eq:VarS_final}
\end{equation}
with
\begin{align}
  \Vet&=\sum_t\Var[Z(t)]=T\big[\ell\,p(1-p)+p^2\,\mathcal C_\ell(0)\big],\nonumber\\
  \Vcorr&=\sum_{t\neq t'}\mathrm{Cov}\big[Z(t),Z(t')\big]=p^2\sum_{t\neq t'}\mathcal C_\ell(t-t'),
  \label{eq:V_def}
\end{align}
where $\mathcal C_\ell(\tau)=\sum_{x,x'<\ell}C(x-x',\tau)$ is the
autocorrelation function of the charge in the window. The equal-time
contribution $\Vet$ consists of the Bernoulli shot noise and the static
charge fluctuations, accumulated independently in every time step, and
is fixed by the stationary state. Transport is therefore encoded
entirely in $\Vcorr$, i.e., in the correlations of the record between
different time steps.

The same structure holds for other protocols
(Appendix~\ref{app:protocols}). For measurements at random times with
rate $\gamma$, the limit $p=\gamma\,\delta t\to0$ yields Campbell's
theorem~\cite{DaleyVereJones2003}, $\Vet=\gamma\,\ell T$ and
$p^2\sum_{t\neq t'}\to\gamma^2\!\int\!\!\int$. For weak measurements of
every site in every time step, $p\to\eta=\tanh\tau$ and
$p(1-p)\to1-\eta^2$, while each measurement multiplies the
coherences of the measured site by $\mathrm{sech}\,\tau$,
Eq.~\eqref{eq:channel_weak}; for measurements at random times, this
yields the dephasing
rate $\gamma_\phi$ of Sec.~\ref{sec:weak}.
% SA-fix: draft.tex introduced q_2 = <q^2> + C(0,0) in the Campbell
% formulation; in the discrete formulation the equal-time terms are
% collected in V_et, Eq. (V_def), and no redefinition is needed.

\subsection{Spectral representation and scaling form}
\label{sec:spectral}

Grouping the pairs of time steps in Eq.~\eqref{eq:V_def} by their
separation (Appendix~\ref{app:rect}) gives
\begin{equation}
  \Vcorr\simeq p^2\!\int_{-T}^{T}\!d\tau\,(T-|\tau|)\,\mathcal C_\ell(\tau).
  \label{eq:rectangular_window}
\end{equation}
This expression is most transparent in Fourier space. We expand the
density correlator in the density modes $\phi_k(x)$ of the chain, i.e.,
plane waves with $k=2\pi m/L$ for periodic boundary conditions (PBCs) and $\cos(kx)$ with $k=\pi m/L$
for open boundaries. The Wiener--Khinchin theorem then yields
\begin{equation}
  \mathcal C_\ell(\tau)=\sum_{k\neq0}v_k^2\int\!\frac{d\omega}{2\pi}\,S(k,\omega)\,e^{-i\omega\tau},
  \qquad
  v_k=\sum_{x<\ell}\phi_k(x),
  \label{eq:WK}
\end{equation}
with the dynamic structure factor $S(k,\omega)$ and the overlap $v_k$
of the window with mode $k$; the $k=0$ mode is absent because the
charge is conserved. Since the triangular weight in
Eq.~\eqref{eq:rectangular_window} is the Fourier transform of
$T^2\,\mathrm{sinc}^2(\omega T/2)$, we obtain
\begin{equation}
  \Vcorr\simeq p^2T^2\sum_{k\neq0}v_k^2\int\!\frac{d\omega}{2\pi}\,
  S(k,\omega)\,\mathrm{sinc}^2\!\Big(\frac{\omega T}{2}\Big).
  \label{eq:spectral_form}
\end{equation}
The correlation contribution is thus a filtered integral of the dynamic
structure factor: the window selects $k\lesssim1/\ell$, and the duration of
the record selects $\omega\lesssim1/T$.

On hydrodynamic scales, the structure factor obeys the dynamical
scaling form
\begin{equation}
  S(k,\omega)\simeq\frac{\chi}{Dk^z}\,
  \mathcal F\!\Big(\frac{\omega}{Dk^z}\Big),
  \qquad
  \int\!\frac{ds}{2\pi}\,\mathcal F(s)=1,
  \label{eq:Sq_scaling}
\end{equation}
with the static susceptibility $\chi$, and with $D$ and $z$ defined in
Eq.~\eqref{eq:omega_k}. For the symmetric generator $W$ of
Sec.~\ref{sec:liouvillian}, each density mode relaxes exponentially,
and $\mathcal F(s)=2/(1+s^2)$ is a Lorentzian; for KPZ transport,
$\mathcal F$ is the KPZ scaling function~\cite{Spohn2014}. With
$s=\omega/(Dk^z)$, the frequency integral in
Eq.~\eqref{eq:spectral_form} becomes $\chi\,g(Dk^zT)$, where
\begin{equation}
  g(x)=\int\!\frac{ds}{2\pi}\,\mathcal F(s)\,\mathrm{sinc}^2\!\Big(\frac{sx}{2}\Big)
  \simeq
  \begin{cases}
    1, & x\ll1,\\
    \mathcal F(0)/x, & x\gg1,
  \end{cases}
  \label{eq:g_def}
\end{equation}
and $g(x)=2(x-1+e^{-x})/x^2$ for the Lorentzian. A mode therefore
contributes $\propto T^2$ while it is frozen, $Dk^zT\ll1$, and
$\propto T/(Dk^z)$ once it has relaxed. For the half-chain window,
$\ell=L/2$, only odd $m$ contribute, with
$\chi v_{k_m}^2=8\,\mathcal C_\ell(0)/(m\pi)^2$
(Appendix~\ref{app:rect}). For open boundaries, $k_mL=m\pi$,
Eq.~\eqref{eq:spectral_form} then takes the scaling form
\begin{align}
  \Vcorr&=p^2\,\mathcal C_\ell(0)\,T^2\;\Psi_z\!\Big(\frac{DT}{L^z}\Big),\nonumber\\
  \Psi_z(u)&=\sum_{m\,{\rm odd}}\frac{8\,g\big((m\pi)^zu\big)}{(m\pi)^2}.
  \label{eq:Psi}
\end{align}
The scaling function $\Psi_z$ depends only on $z$, on $\mathcal F$, and
on the geometry of the window, and $u=DT/L^z$ measures the duration of
the record in units of the hydrodynamic time. With
$\mathcal C_\ell(0)\simeq\chi L/4$, the two limits of $g$ yield
\begin{equation}
  \Vcorr\simeq
  \begin{cases}
    p^2\,\mathcal C_\ell(0)\,T^2\;\propto\;\chi\,L\,T^2, & T\ll L^z/D,\\[4pt]
    c_z\,p^2\,\mathcal C_\ell(0)\,\dfrac{L^zT}{D}\;\propto\;\chi\,\dfrac{L^{z+1}T}{D}, & T\gg L^z/D,
  \end{cases}
  \label{eq:Var_finite}
\end{equation}
with $c_z=8\mathcal F(0)\sum_{m\,{\rm odd}}(m\pi)^{-(2+z)}$, e.g., $c_2=1/6$
for diffusion. For short windows, the charge in the window is frozen,
and $\Vcorr$ grows as $T^2$. For long windows, the slowest mode,
$k_1=\pi/L$, dominates: $T/\tau_{\rm hydro}$ nearly independent blocks of
duration $\tau_{\rm hydro}\sim L^z/D$ add up to the universal law
$L^{z+1}T/D$. The exponent $z$ thus enters both the long-time law and
the scaling variable, whereas $D$ sets the crossover and the long-time
amplitude.

The law $L^{z+1}T$ rests on the conservation of the measured charge.
Since $\omega_k\to0$ for $k\to0$, the memory of the record grows with the
system size, $\tau_{\rm hydro}\sim L^z/D$, and multiplies the extensive
static fluctuations, $\mathcal C_\ell(0)\propto L$. For an observable
that is not protected by a conservation law, correlations decay on a
microscopic time independent of $L$, such that $\Vcorr\propto LT$ scales
like the equal-time contribution and carries no dynamical exponent.
Likewise, if the conservation law is weakly violated at a rate $\Gamma$,
the density modes acquire a finite lifetime, and the hydrodynamic growth
is cut off once $L^z/D\gtrsim1/\Gamma$.

The finite system size is essential here. For a window in an infinite
system, modes down to $k\sim(DT)^{-1/z}$ contribute, and
Eq.~\eqref{eq:spectral_form} instead gives
$\Vcorr\propto\chi\,\ell^2T^{2-1/z}/D^{1/z}$ for $T\gg\ell^z/D$. The quantum
correction of Sec.~\ref{sec:decomposition} leaves this structure
intact:
% [C-27Nov 9] was: "it rescales the weights by $\mathcal Z$ and shifts $D$ by $\delta D$."
\revc{it shifts $D$ by $\delta D$ and changes the weights of the density
modes only at relative order $\omega_k\tau_{\rm coh}$.}
% SA-fix: draft.tex derived the spectral form, Eqs. (WK)-(Sq_scaling),
% for a continuous k and obtained Var ~ L^2 T^{(2z-1)/z} in the long-time
% regime, which it then rewrote as L^{z+1} T Phi(u). The former is the
% infinite-system result (lower cutoff k ~ (DT)^{-1/z}); in a finite
% chain the smallest wave number is pi/L, which yields L^{z+1}T/D. The
% sharp cutoffs of draft.tex are replaced by the exact function g(x).

%%%%%%%%%%%%%%%%%%%%%%%%%%%%%%%%%%%%%%%%%%%%%%%%%%%%%%%%%%%%%%%%%%%%%%%%%%%
\section{Higher moments: linked-cluster expansion}
\label{sec:cumulants}
%%%%%%%%%%%%%%%%%%%%%%%%%%%%%%%%%%%%%%%%%%%%%%%%%%%%%%%%%%%%%%%%%%%%%%%%%%%

The variance captures the two-point correlations of the transport
process, but it is not sensitive to non-Gaussian fluctuations. We therefore
extend the analysis to the higher cumulants $\kappa_m(S)$, which are
likewise linear in the averaged dynamics and accessible without
postselection. A linked-cluster expansion separates local from
hydrodynamic contributions at every order, and the hydrodynamic
contributions obey a scaling form whose exponents fan out linearly in
$m$, with slope $z$. Derivations are given in
Appendix~\ref{app:cumulants}.

\subsection{Linked-cluster expansion}

We consider measurements at random space-time points
$\mathsf r=(x,t)$ with rate $\gamma$, i.e., the Poisson limit of
Sec.~\ref{sec:variance}, in a window $R$ of volume $V=\ell T$.
Conditioned on the history of the measured density $q(\mathsf r)$, the
recorded charge is a Poisson sum with cumulants
$\kappa_n(S\,|\,q)=\gamma\int_R d\mathsf r\,q(\mathsf r)^n$ (Campbell's
theorem). Averaging over the histories with the law of total cumulance
yields the linked-cluster expansion
\begin{equation}
  \kappa_m(S)=\sum_{\pi}\gamma^{k}\!\int_{R^{k}}\!d\mathsf r_1\cdots d\mathsf r_k\,
  \kappa\big(q^{n_1}(\mathsf r_1),\dots,q^{n_k}(\mathsf r_k)\big),
  \label{eq:bell}
\end{equation}
where $\pi$ runs over the set partitions of $\{1,\dots,m\}$ into $k$ blocks
of sizes $n_1,\dots,n_k$. Arguments in the same block coincide in
space-time and enter through the power $q^n$.
Equation~\eqref{eq:bell} holds for arbitrary outcomes $q$. With
$q_i\equiv q(\mathsf r_i)$ and the connected correlators
$C_k(\mathsf r_1,\dots,\mathsf r_k)=\kappa(q_1,\dots,q_k)$, the lowest orders
read
\begin{align}
  \kappa_2&=\gamma\!\int_R\!\langle q^2\rangle+\gamma^2\!\int_{R^2}\!C_2,\nonumber\\
  \kappa_3&=\gamma\!\int_R\!\langle q^3\rangle
  +3\gamma^2\!\int_{R^2}\!\kappa\big(q_1^2,q_2\big)+\gamma^3\!\int_{R^3}\!C_3,\nonumber\\
  \kappa_4&=\gamma\!\int_R\!\langle q^4\rangle
  +4\gamma^2\!\int_{R^2}\!\kappa\big(q_1^3,q_2\big)
  +3\gamma^2\!\int_{R^2}\!\kappa\big(q_1^2,q_2^2\big)\nonumber\\
  &\quad+6\gamma^3\!\int_{R^3}\!\kappa\big(q_1^2,q_2,q_3\big)
  +\gamma^4\!\int_{R^4}\!C_4,
  \label{eq:linked_general}
\end{align}
where the prefactors count the partitions of each type.

In all setups considered here, the outcomes are binary, $q=\pm1$, and
Eq.~\eqref{eq:linked_general} simplifies. In this case, $q^n=q$ for odd
$n$ and $q^n=1$ for even $n$, and a joint cumulant with a constant
entry vanishes unless that entry is the only one. Hence, only
partitions into odd blocks contribute, together with the single block
for even $m$. With $C_1=\bar q$, we obtain
\begin{align}
  \kappa_2&=\gamma V+\gamma^2\!\int_{R^2}\!C_2,\nonumber\\
  \kappa_3&=\gamma V\bar q+\gamma^3\!\int_{R^3}\!C_3,\nonumber\\
  \kappa_4&=\gamma V+4\gamma^2\!\int_{R^2}\!C_2+\gamma^4\!\int_{R^4}\!C_4,
  \label{eq:linked_cluster}
\end{align}
which reduces to Campbell's theorem, Eq.~\eqref{eq:campbell}, for $m=2$.
At every order, the cumulant thus consists of local terms, fixed by
lower-order correlators, and of the all-distinct contribution
\begin{equation}
  \kappa_m^{\rm corr}=\gamma^m\!\int_{R^m}\!d\mathsf r_1\cdots d\mathsf r_m\,C_m(\mathsf r_1,\dots,\mathsf r_m),
  \label{eq:kappa_corr}
\end{equation}
which generalizes $\Vcorr$ and carries the transport information at
order $m$. Notably, the record is non-Gaussian even for Gaussian
density fluctuations, $C_{k\ge3}=0$, because the local terms stem from
the discreteness of the measurement events.
% SA-fix: draft.tex wrote the coincident blocks as products of local
% connected moments, q_c^2(z1) q_c(z2), and concluded that a Gaussian
% field gives kappa_{m>=3}=0. The coincident blocks enter through joint
% cumulants of the powers q^n (law of total cumulance); for q = +-1 these
% reduce to Eq. (linked_cluster), whose local terms do not vanish.

For the Bernoulli sampling of the circuit, the contribution of the
random measurement pattern can be removed exactly. Conditioned on the
history, each of the $V$ space-time points is measured independently
with probability $p$, and the cumulants of $S$ follow from those of the
record at $p=1$, denoted by $Q$,
\begin{align}
  \kappa_2(S)&=V\,b_2+p^2\,\kappa_2(Q),\nonumber\\
  \kappa_3(S)&=b_3\,\kappa_1(Q)+p^3\,\kappa_3(Q),\nonumber\\
  \kappa_4(S)&=V\,b_4+4p\,b_3\,\kappa_2(Q)+p^4\,\kappa_4(Q),
  \label{eq:shot_removal}
\end{align}
with the Bernoulli cumulants $b_2=p(1-p)$, $b_3=b_2(1-2p)$, and
$b_4=b_2(1-6p+6p^2)$. For $p=\gamma\,\delta t\to0$, all $b_k\to p$, and
Eq.~\eqref{eq:linked_cluster} is recovered. For the discrete-time
records of Sec.~\ref{sec:results}, we evaluate $\kappa_m^{\rm corr}$ as the
sum of the joint cumulants of the record over $m$ distinct time steps.

\subsection{Universal scaling and non-Gaussianity}

The hydrodynamic contribution~\eqref{eq:kappa_corr} inherits the
dynamical scaling of the connected correlators,
\begin{equation}
  C_m(bx_i,b^zt_i)=b^{-x_m}\,C_m(x_i,t_i),\qquad b>0,
  \label{eq:dynscal}
\end{equation}
with time measured in units of $1/D$ and the scaling dimension $x_m$.
Rescaling $x_i=Ly_i$ and $t_i=L^zs_i$ in Eq.~\eqref{eq:kappa_corr} gives
\begin{equation}
  \kappa_m^{\rm corr}=\gamma^m L^{m(1+z)-x_m}\,\mathcal I_m(u),
  \qquad u=\frac{DT}{L^z},
  \label{eq:kappa_rescaled}
\end{equation}
where $\mathcal I_m(u)$ is the integral of $C_m$ over $m$ rescaled points
with times in $[0,u]$. For short windows, the charge in the window is
frozen, so that $\mathcal I_m(u)\simeq A_mu^m$, and the extensivity of its
equal-time cumulants, $\kappa_m^{\rm corr}\propto L$, fixes $x_m=m-1$. For
long windows, $C_m$ decays in all relative times by clustering, and
$\mathcal I_m(u)\simeq B_mu$. Together,
\begin{align}
  \kappa_m^{\rm corr}&=\gamma^mL\,T^m\,F_m(u)\nonumber\\
  &\simeq
  \begin{cases}
    \gamma^mA_m\,L\,T^m, & T\ll L^z/D,\\[3pt]
    \gamma^mB_m\,L^{z(m-1)+1}\,T, & T\gg L^z/D,
  \end{cases}
  \label{eq:kappa_long}
\end{align}
with the universal scaling function $F_m(u)=u^{-m}\mathcal I_m(u)$; for
$m=2$, this reproduces Eq.~\eqref{eq:Var_finite}. The local terms with
$k<m$ distinct points scale in the same way,
\begin{equation}
  \gamma^k\!\int_{R^k}\!C_k\propto L^{z(k-1)+1}\,T,
  \label{eq:X_scaling}
\end{equation}
and are suppressed by at least a factor $L^{-z}$ for long windows.
The exponents $\theta_m=z(m-1)+1$ grow linearly with $m$, with
slope $z$. They rest on the extensivity of the equal-time cumulants,
$x_m=m-1$, and are thus the prediction for Gaussian hydrodynamics, in
which the fluctuations of the window charge become Gaussian for
$L\to\infty$. For diffusion, $z=2$, Eq.~\eqref{eq:kappa_long} predicts
$L^3T$, $L^5T$, and $L^7T$ for $m=2,3,4$; the last is confirmed by the
fourth cumulant of the circuit, $\kappa_4^{\rm corr}/T\propto L^{7.01}$--$L^{7.05}$
(Sec.~\ref{sec:results_u1}).
% SA-fix: draft.tex obtained k_m ~ L^{mz-m+1}T from the same rescaling;
% the exponent m(1+z)-(m-1)-z equals z(m-1)+1. It reproduces
% Var ~ L^{z+1}T at m=2.

The same scaling form determines the dimensionless ratios
$\mathrm{Skew}=\kappa_3/\kappa_2^{3/2}$ and $\mathrm{Kurt}=\kappa_4/\kappa_2^2$,
\begin{equation}
  \frac{\kappa_m^{\rm corr}}{(\kappa_2^{\rm corr})^{m/2}}
  =L^{1-m/2}\,\frac{F_m(u)}{F_2(u)^{m/2}}
  \;\propto\;\big(L\,u\big)^{1-m/2}\quad(u\gg1).
  \label{eq:ratios}
\end{equation}
At fixed $u$, the skewness and the excess kurtosis therefore decay as
$L^{-1/2}$ and $L^{-1}$, as in the
fluctuating hydrodynamics of the symmetric exclusion
process~\cite{Derrida2007,Bertini2015}. A record that remains
non-Gaussian for $L\to\infty$, i.e., whose ratios stay finite, instead
requires $\kappa_m^{\rm corr}\propto(\kappa_2^{\rm corr})^{m/2}$, i.e.,
$\kappa_m^{\rm corr}/T\propto L^{z(m-1)+m/2}$ at fixed $u$, which exceeds
$L^{\theta_m}$ for $m>2$. The second cumulant thus determines the
dynamical exponent, and a deviation of the higher cumulants from
$\theta_m$ is the diagnostic of non-Gaussian hydrodynamics.
% SA-fix: draft.tex wrote Skew = F_3/F_2^{3/2} and Kurt = F_4/F_2^2,
% dropping the factor L^{1-m/2}.

%%%%%%%%%%%%%%%%%%%%%%%%%%%%%%%%%%%%%%%%%%%%%%%%%%%%%%%%%%%%%%%%%%%%%%%%%%%
\section{Models and numerical results}
\label{sec:results}
%%%%%%%%%%%%%%%%%%%%%%%%%%%%%%%%%%%%%%%%%%%%%%%%%%%%%%%%%%%%%%%%%%%%%%%%%%%

We now investigate the predictions of Secs.~\ref{sec:variance}
and~\ref{sec:cumulants} in the four setups introduced in
Sec.~\ref{sec:intro}. In each setup, we record the charge $S$ in one half
of the system, $\ell=L/2$, and decompose its variance into the
equal-time contribution $\Vet$ and the correlation contribution $\Vcorr$,
Eq.~\eqref{eq:VarS_final}. The equal-time contribution collects the shot
noise and the static charge fluctuations of the individual time steps;
it is fixed by the stationary state and carries no information on
transport. Transport is encoded in the
correlation contribution, which for long windows is the product of the
static fluctuations of the window charge, $\propto L$, and their
relaxation time, $\propto L^z/D$. We therefore extract the dynamical
exponent from the scaling $\Vcorr\propto L^{z+1}T$ and from the collapse
of the time dependence onto the scaling form~\eqref{eq:Psi}. For the
$U(1)$-symmetric circuit, we additionally analyze the fourth cumulant.
Throughout, $T$ is measured in time steps.

In all setups, the particle number $N$ is fixed, and\revt{, except with
feedback (Sec.~\ref{sec:results_xx}),} the stationary
state is the uniform mixture over all configurations with $N$ particles
and density $\rho=N/L$. Since the total charge cannot fluctuate, the
occupations of different sites are anticorrelated,
$\mathrm{Cov}(n_i,n_j)=\rho(1-\rho)\,\tfrac{L}{L-1}\,(\delta_{ij}-\tfrac1L)$,
and the static variance of the window charge is exactly
\begin{equation}
  \mathcal C_\ell(0)=4\rho(1-\rho)\,\frac{\ell\,(L-\ell)}{L-1}
  =\frac L4\,f_L,\qquad f_L\equiv\frac{L}{L-1},
  \label{eq:C0_exact}
\end{equation}
at half filling and $\ell=L/2$. The covariance matrix is proportional to
the projector onto the modes with $k\neq0$, so every such mode carries
the same factor $f_L$ in the static fluctuations. For the circuit, the
full correlator factorizes exactly, and $f_L$ multiplies the entire
correlation contribution (Appendix~\ref{app:exactSEP}); for the \revt{monitored
chains without feedback}, $f_L$ is the exact prefactor of the static
fluctuations only\revt{; with feedback, the stationary state is not
uniform, and we do not divide by $f_L$}. This correction vanishes for $L\to\infty$, but lowers
the effective exponent of a power-law fit by $1/(L-1)$. We divide out
the exact static prefactor by analyzing the rescaled quantity
\begin{equation}
  \frac{\Vcorr}{f_L\,T}\propto L^{z+1},
  \label{eq:Vcorr_rescaled}
\end{equation}
which all fits and collapses below use\revt{, except with feedback}, for the circuit with open
boundary conditions (OBCs) and for the \revt{monitored} chains with
periodic boundary conditions (PBCs) alike; the equal-time contribution
and the fourth cumulant are not rescaled.

The statistical cost of this analysis does not grow with the system
size. % [C-27Nov 12] N -> N_traj (N is the particle number)
The variance estimated from \revc{$N_{\rm traj}$} trajectories has the relative
error \revc{$\sqrt{(2+\mathrm{Kurt})/N_{\rm traj}}$}, where the excess kurtosis of the
record is bounded and decays with $L$, Eq.~\eqref{eq:ratios}. For long
windows, where $\Vcorr$ dominates the variance, the relative error of
$\Vcorr$ is therefore \revc{$\simeq\sqrt{2/N_{\rm traj}}$}, independently of $L$.

%%%%%%%%%%%%%%%%%%%%%%%%%%%%%%%%%%%%%%%%%%%%%%%%%%%%%%%%%%%%%%%%%%%%%%%%%%%
\subsection{$U(1)$-symmetric random circuits}
\label{sec:results_u1}

\begin{figure*}[t]
\centering
\includegraphics[width=\textwidth]{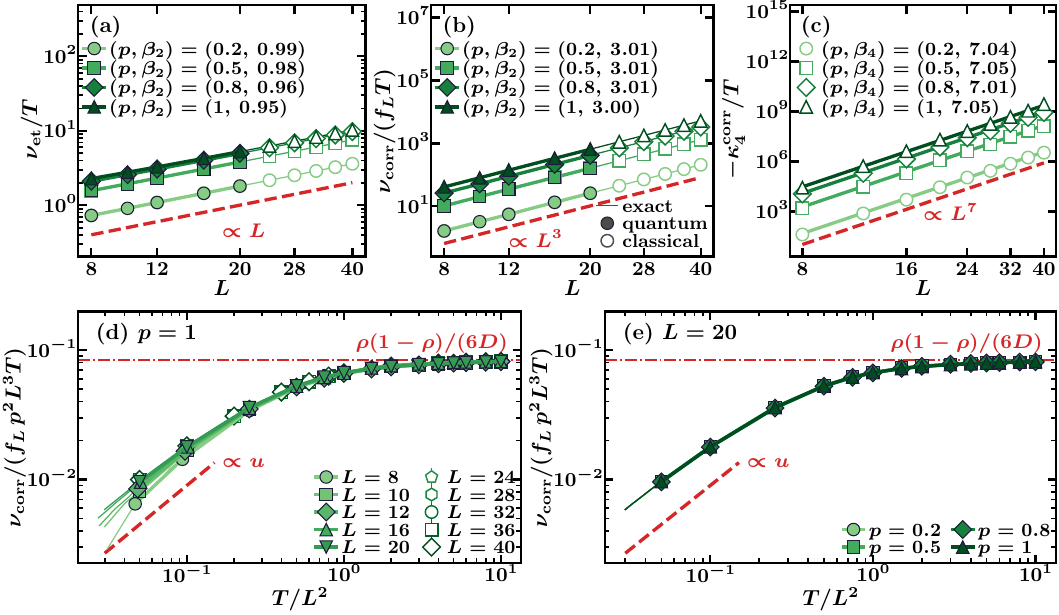}
\caption{%
  \textbf{Record statistics of the $U(1)$-symmetric random circuit.}
  (a)~Equal-time contribution $\Vet/T$ and (b)~rescaled correlation
  contribution $\Vcorr/(f_LT)$, Eq.~\eqref{eq:Vcorr_rescaled}, as
  functions of the system size $L$ at $T=10L^2$ for measurement
  probabilities $p=0.2$, $0.5$, $0.8$, and $1$.
  (c)~All-distinct contribution to the fourth cumulant,
  $-\kappa_4^{\rm corr}/T$, Eq.~\eqref{eq:kappa_corr}, as a function of $L$
  at $T=10L^2$, obtained from the classical simulations.
  (d),~(e)~Collapse of $\Vcorr/(f_L\,p^2L^3T)$ as a function of
  $T/L^2=u/D$ (d)~for all $L$ at $p=1$ and (e)~for all $p$ at $L=20$.
  Filled symbols correspond to quantum trajectories of the monitored circuit
  ($L=8$--$20$), and open symbols to classical simulations of the
  averaged dynamics, i.e., the symmetric exclusion process read out by
  Bernoulli measurements with probability $p$ ($L=8$--$40$). The solid
  lines show the exact results, Eqs.~\eqref{eq:C_exact_diff}
  and~\eqref{eq:C_exact_eq}, in (a), (b), (d), and (e)\revt{, and the prediction
  $-\kappa_4/T=p^4L^7/70$ of macroscopic fluctuation theory in (c)}. The red dashed lines indicate the predicted
  scaling, $\propto L$ in (a), $\propto L^3$ in (b), $\propto L^7$ in (c),
  and the short-window behavior $\propto u$ in (d) and (e); the
  dash-dotted lines indicate the hydrodynamic prediction
  $\rho(1-\rho)/(6D)$ with $D=1/2$.
  The legends give $(p,\beta_2)$ in (a) and (b) and $(p,\beta_4)$ in (c),
  where $\beta_2$ and $\beta_4$ are the exponents of power-law fits
  $\propto L^{\beta_m}$ to the classical data for $L=8$--$40$; the
  predictions are $\beta_2=1$ in (a), $\beta_2=z+1=3$ in (b), and
  $\beta_4=3z+1=7$ in (c).
  The chains have OBCs and are at half filling, and the window is
  $\ell=L/2$. The results are averaged over at least $10^4$
  quantum trajectories and at least $10^7$ classical
  trajectories.
}
\label{fig:u1}
\end{figure*}

We first consider $U(1)$-symmetric random circuits, whose averaged
dynamics is exactly a brickwork symmetric exclusion process
(Sec.~\ref{sec:decomposition}). Each time step consists of a brickwork
layer of independently drawn two-site gates
$\hat U=e^{i\phi_0}\ket{00}\!\bra{00}\oplus u\oplus e^{i\phi_1}\ket{11}\!\bra{11}$,
with $u\in U(2)$ Haar random and $\phi_{0,1}$ uniformly distributed,
followed by projective density measurements of each site with
probability $p$. We simulate chains of $L=8$--$20$ sites with OBCs at
half filling for $p\in\{0.2,0.5,0.8,1\}$, running each trajectory for
$T=10L^2$ time steps from a random product state with $N=L/2$ particles,
which is stationary under the averaged dynamics.

Since the quantum correction vanishes identically for this circuit,
$\E_{\rm qu}=0$, the record statistics can be computed exactly. Each
averaged gate replaces the two occupations on its bond by their mean,
so the mean occupations propagate linearly,
$\E[\mathbf n(t')\,|\,\mathbf n(t)]=M_{t\to t'}\mathbf n(t)$. Combined with the
static covariance matrix $C_0$ of the uniform distribution given above,
this yields the record correlator in closed form
(Appendix~\ref{app:exactSEP}),
\begin{align}
  C_Z(t,t')&=4p^2\,\mathbf v^\top M_{t\to t'}C_0\,\mathbf v,
  \qquad t'>t,\label{eq:C_exact_diff}\\
  C_Z(t,t)&=\ell\,p(1-p)+4p^2\,\mathbf v^\top C_0\,\mathbf v,
  \label{eq:C_exact_eq}
\end{align}
where $\mathbf v$ is the indicator vector of the window. Swaps with
probability $1/2$ per bond and layer give the transport coefficient
$D=1/2$ (Appendix~\ref{app:exactSEP}), and with
$\mathcal C_\ell(0)\simeq\rho(1-\rho)L$, which holds up to the factor
$f_L$, Eq.~\eqref{eq:Var_finite} predicts
\begin{equation}
  \Vcorr\simeq
  \begin{cases}
    p^2\rho(1-\rho)\,L\,T^2, & T\ll L^2,\\[3pt]
    p^2\dfrac{\rho(1-\rho)}{6D}\,L^3T, & T\gg L^2,
  \end{cases}
  \label{eq:Var_exact_asymp}
\end{equation}
i.e., $\Vcorr/f_L\to p^2L^3T/12$ at half filling, with the crossover
at $T\sim L^2/D=2L^2$.

The two contributions to the variance are shown versus system size in
Figs.~\ref{fig:u1}(a) and~\ref{fig:u1}(b). For all measurement rates,
they agree with the exact averages within statistical errors. The
equal-time contribution grows linearly with $L$, since shot noise and
static fluctuations add up site by site. The rescaled correlation
contribution scales as $\Vcorr/(f_LT)\propto L^{3.00}$--$L^{3.02}$ for the
quantum trajectories ($L=8$--$20$) and $\propto L^{3.01}$ for the classical
simulations ($L=8$--$40$), in agreement with the diffusive scaling
$L^{z+1}=L^3$. Where both are available, quantum and classical data
agree within statistical errors, as they must for $\E_{\rm qu}=0$.

The time dependence confirms this picture. Plotted versus $T/L^2$, the
quantity $\Vcorr/(f_L\,p^2L^3T)$ collapses onto a single curve for all
system sizes, Fig.~\ref{fig:u1}(d).
The curve grows linearly for short windows, during which the charge in
the window remains frozen, and saturates at the hydrodynamic plateau
$\rho(1-\rho)/(6D)=1/12$ for long windows, which contain many
independent relaxation times, in quantitative agreement with
Eq.~\eqref{eq:Var_exact_asymp}. The curves for different measurement
rates are indistinguishable, Fig.~\ref{fig:u1}(e), and the fitted
exponents are the same for all $p$: the measurements merely sample a
classical process that is independent of $p$, so the measurement rate
enters only through the prefactor $p^2$ and not through the universal
properties of the record. The record therefore determines
both the dynamical exponent, through the collapse, and the transport
coefficient, through the plateau.

At half filling, the averaged dynamics is invariant under particle-hole conjugation, $n\to1-n$, which
flips every outcome. All odd cumulants of $S$ therefore vanish, which
we confirm for $\kappa_3$, and the leading non-Gaussian cumulant is
$\kappa_4$. Its correlation contribution requires many more samples
than the variance. The quantum trajectories ($L=8$--$20$,
$\sim10^5$ trajectories) resolve $\kappa_4^{\rm corr}$ and are consistent
with the classical simulations within statistical errors. For the
scaling analysis, we use the classical simulations: since $\E_{\rm qu}=0$, the record of the circuit is
statistically identical to that of the symmetric exclusion process read
out by Bernoulli measurements with probability $p$, which we sample
directly for $L=8$--$40$ with at least $10^7$ trajectories. For
$L\le12$, the sampled cumulants agree with exact transfer-matrix values
within statistical errors. The all-distinct contribution $\kappa_4^{\rm corr}$,
Eq.~\eqref{eq:kappa_corr}, which dominates the fourth cumulant for long
windows, is shown in Fig.~\ref{fig:u1}(c). It is negative and scales as
$L^{7.04}$, $L^{7.05}$, $L^{7.01}$, and $L^{7.05}$ for $p=0.2$, $0.5$, $0.8$,
and $1$, respectively, in agreement with the predicted exponent
$\theta_4=3z+1=7$, Eq.~\eqref{eq:kappa_long}. \revt{Its amplitude agrees with
macroscopic fluctuation theory of the symmetric exclusion
process~\cite{Bertini2015,Derrida2007}, which gives $\kappa_4/T=-p^4L^7/70$ for
the open chain with a half-chain window and $D=1/2$
% [C-27Nov 3] added: reference to the new appendix
\revc{(Appendix~\ref{app:mft})} [solid lines in
Fig.~\ref{fig:u1}(c)].} Since $\theta_4$ grows with
slope $3$ in $z$, compared to slope $1$ for the variance, the fourth
cumulant discriminates between dynamical exponents three times more
sharply. Taken together, the $U(1)$ circuit confirms the predictions of
Secs.~\ref{sec:variance} and~\ref{sec:cumulants}.

%%%%%%%%%%%%%%%%%%%%%%%%%%%%%%%%%%%%%%%%%%%%%%%%%%%%%%%%%%%%%%%%%%%%%%%%%%%
\subsection{\revt{Monitored Hamiltonian chains}}
\label{sec:results_weak}

In the remaining setups, a chain \revt{is monitored with the Kraus
operators of Sec.~\ref{sec:weak}: each time step consists of a
measurement of every site, performed in a random order, followed by the
unitary evolution $e^{-i\hat H\,dt}$; for the free fermions with feedback
(Sec.~\ref{sec:results_xx}), outcome-conditioned gates replace the
Hamiltonian evolution.} A measurement of site
$\ell$ yields $\sigma=+1$ with probability
$\tfrac12[1+\tanh(\tau)\langle\hat O_\ell\rangle]$ and updates the state with
$\hat K_{\sigma,\ell}$. Unless otherwise specified, we simulate chains of $L$ sites with PBCs at half
filling, starting from random product states with $N=L/2$ particles,
which are stationary on average\revt{; the free fermions start from a
random Gaussian state (Sec.~\ref{sec:results_xx}).} Fixing $N$ in every trajectory, as for the circuit,
is essential. For initial states with a fluctuating particle number,
such as generic random product states, the conserved total charge
differs from trajectory to trajectory and never relaxes; at half filling, this adds a
contribution $\eta^2(\ell^2/L)\,T^2$ to $\Vcorr$, which masks the
hydrodynamic term. It can be removed by analyzing the difference of the
records of the two halves of the chain, from which the total charge
drops out. Since every site is
measured in every time step, the results of Sec.~\ref{sec:variance}
apply with $p$ replaced by $\eta=\tanh\tau$ and $p(1-p)$ by $1-\eta^2$
(Appendix~\ref{app:protocols}).

Since $\Lcal(\mathbb 1)=0$ for every Hamiltonian obeying
Eq.~\eqref{eq:strong_U1}, the stationary state is the uniform mixture in
the sector with $N$ particles, independently of $\hat H$. The equal-time
contribution is therefore model independent,
\begin{equation}
  \frac{\Vet}{T}=\ell\,(1-\eta^2)+\eta^2\,\frac{\ell^2}{L-1},
  \qquad \ell=\frac L2,
  \label{eq:Vet_weak}
\end{equation}
at half filling, and depends on the measurement strength, but neither
on $\hat H$ nor on $dt$\revt{, for every protocol without feedback; with
feedback, the stationary state is not the uniform mixture
(Sec.~\ref{sec:results_xx})}.

For PBCs, the wave numbers of the density modes are twice those for
OBCs, so every mode relaxes faster by a factor $2^z$
(Appendix~\ref{app:rect}), and the long-window limit becomes
\begin{equation}
  \Vcorr\simeq c_z^{\rm PBC}\,\eta^2\,\mathcal C_\ell(0)\,\frac{L^zT}{D},
  \qquad c_z^{\rm PBC}=2^{-z}c_z,
  \label{eq:Vcorr_ring}
\end{equation}
e.g., $c_2^{\rm PBC}=1/24$, with $\mathcal C_\ell(0)=\ell^2/(L-1)$,
Eq.~\eqref{eq:C0_exact}. The plateau of the rescaled quantity
$\Vcorr/(f_L\,\eta^2L^{z+1}T)$ thus equals $c_z^{\rm PBC}/(4D)\propto1/D$,
which allows us to track the transport coefficient versus the
measurement strength. In the collapses, we plot this quantity
versus $T/L^z=u/D$.

%%%%%%%%%%%%%%%%%%%%%%%%%%%%%%%%%%%%%%%%%%%%%%%%%%%%%%%%%%%%%%%%%%%%%%%%%%%
%%%%%%%%%%%%%%%%%%%%%%%%%%%%%%%%%%%%%%%%%%%%%%%%%%%%%%%%%%%%%%%%%%%%%%%%%%%
\subsection{Monitored free fermions without and with feedback}
\label{sec:results_xx}

\begin{figure*}[t]
\centering
\includegraphics[width=\textwidth]{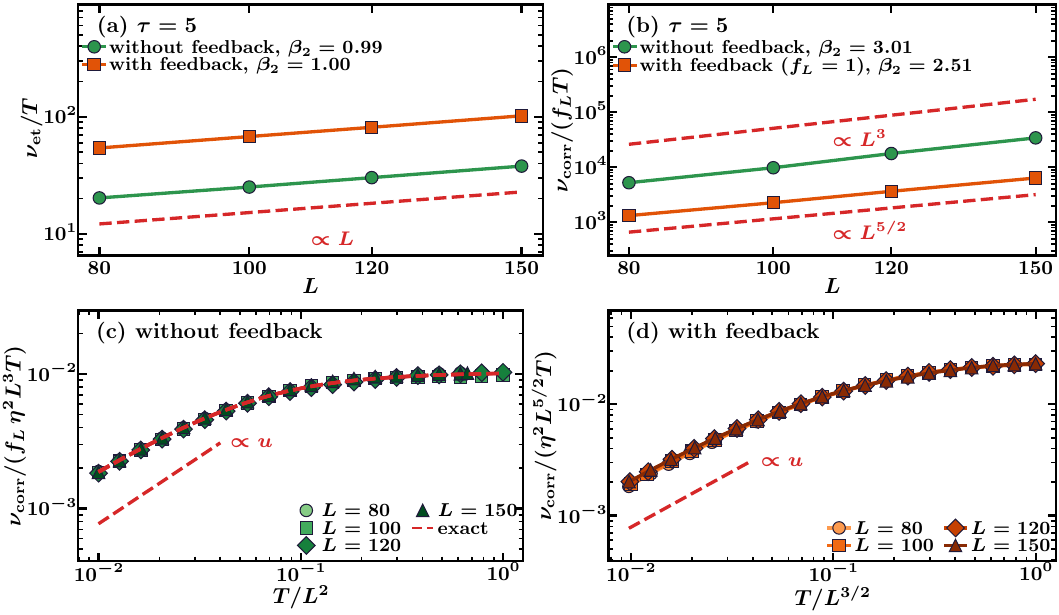}
\caption{%
  \textbf{Record statistics of the monitored free fermion chain without
  and with feedback.}
  (a)~Equal-time contribution $\Vet/T$ and (b)~rescaled correlation
  contribution $\Vcorr/(f_LT)$, Eq.~\eqref{eq:Vcorr_rescaled}, as
  functions of the system size $L$ with $\tau=5$ for both protocols and at the longest
  window, $T=L^2$ without and $T=L^{3/2}$ with feedback\revt{; with feedback,
  $f_L$ is set to $1$}. \revt{The feedback gate angle is $g=1$.}
  (c)~Collapse of $\Vcorr/(f_L\,\eta^2L^{3}T)$ as a function of $T/L^2$
  without feedback and (d)~collapse of \revt{$\Vcorr/(\eta^2L^{5/2}T)$} as a
  function of $T/L^{3/2}$ with feedback, with $\eta=\tanh\tau$.
  The red dashed lines indicate the scaling $\propto L$ in (a), the
  diffusive scaling $\propto L^{3}$ and the KPZ scaling $\propto L^{5/2}$
  in (b), and the short-window behavior $\propto u$ in (c) and (d).
  The solid line in (a) is Eq.~\eqref{eq:Vet_weak} \revt{for the protocol without feedback}.
  \revc{In (c), the markers are the simulation data and the dashed red
  lines the exact result, Eq.~\eqref{eq:CZ_ff}, for each $L$.} % [C-27Nov 7b]
  The legends in (a) and (b) give the exponent $\beta_2$ of a power-law
  fit $\propto L^{\beta_2}$ for $L=80$--$150$.
  \revt{The system has PBCs and is at
  half filling,} and the window is $\ell=L/2$. The results are averaged
  over $10^4$ trajectories.
}
\label{fig:xx}
\end{figure*}
We now turn to a model of free fermions on a one-dimensional chain subject to the Hamiltonian evolution $\hat H_0=-\sum_{j}\big( \hat c^\dagger_j \hat c_{j+1}+ \hat c^\dagger_{j+1}\hat c_j\big)$\revt{, which is equivalent to the XX chain with $J_{xy}=2$ after a Jordan--Wigner transformation}. The measurement operators of Sec.~\ref{sec:weak} are exponentials of the fermion density, so each quantum trajectory remains Gaussian and we can efficiently simulate the evolution as a quantum state diffusion (QSD) of a Gaussian state \cite{Cao2019}. We
simulate chains of $L=80$--$150$ sites, initialized with a random Gaussian state, with periodic boundary conditions
(PBCs) at half filling, without and with feedback
(Fig.~\ref{fig:xx}). In the following, we restrict to strong monitoring, $\tau=5$. 

Without feedback, we use the protocol of Sec.~\ref{sec:results_weak}:
in each time step, every site is measured in a random order,
and this is followed by the evolution $e^{-i\hat H_0 dt}$ with $dt=1$. At strong monitoring, measuring projects the system into a Fock state. The mean occupations therefore propagate exactly according to
\begin{align*}
    \mathbb{E}[n_i(t+1)\mid \mathbf{n}(t)]
=\sum_j M_{ij}n_j(t),
\qquad
M_{ij}=\left|\langle i|e^{-iH_0dt}|j\rangle\right|^2.
\end{align*}
Thus, the evolution of the mean occupations is governed by the classical stochastic propagation matrix $M$. \revt{Since the record is linear in the occupations, its correlator follows exactly, as for the circuit,
\begin{equation}
  C_Z(t,t')=4\eta^2\,v^{\mathsf T}M^{t'-t}C_0\,v,
  \label{eq:CZ_ff}
\end{equation}
where $v$ is the indicator vector of the window and $C_0$ the static
covariance matrix of the occupations at fixed $N$. The resulting $\Vcorr$
agrees with the data at all window lengths\revc{ [dashed lines in
Fig.~\ref{fig:xx}(c)]}.} For periodic boundary conditions, the plateau of the rescaled correlation contribution is\revt{, from
Eq.~\eqref{eq:Vcorr_ring},}
$\nu_{\mathrm{corr}}/f_L\eta^2 L^3T=1/96D$ with $D=1$, having set the Hamiltonian hopping amplitude to unity.
The symmetric hopping dynamics also implies that no net current can arise: the
averaged dynamics is unital, so the uniform state is stationary, and the
\revt{propagation matrix is symmetric, $M_{ij}=M_{ji}$.}
The classical process thus obeys detailed balance and carries no current
at any density, $j(\rho)=0$, which excludes the KPZ nonlinearity.

With feedback \cite{Buchhold2022,Sierant2023,Das2024,Chahine2026,Doerstel2026,Doerstel2026FirstPassage,Feldmeier2026, friedman2023, lemaire2024}, we pick every site in a random order and perform the measurement. Each measurement outcome is followed by a hopping gate
$\hat U_{\sigma,\ell}=\exp[ig \hat T_{\ell,\ell+\sigma}]$, where $\hat T_{\ell,m}=c^\dagger_\ell c^{\phantom{\dagger}}_{m}+c^\dagger_{m}c^{\phantom{\dagger}}_{\ell}$ introduces a coherent hopping with strength $g\in[0,\tfrac\pi2]$ between the monitored site $\ell$ and site $\ell+\sigma$, which depends on the measurement outcome. In this work, we set $g=1$. This feedback gate is the only
unitary dynamics applied in this protocol and no Hamiltonian evolution is applied.
With feedback, the Kraus operators are $\hat U_{\sigma,\ell}\hat K_{\sigma,\ell}$, which preserve Gaussianity. The record correlator is given by Eq.~\eqref{eq:meas2} with these
operators in the outcome-weighted map and in the averaged channel;
Eq.~\eqref{eq:decomposition_raw} does not apply, since it relies on
$\hat K_\sigma^\dagger=\hat K_\sigma$.
Both choices move charge to the right: $\sigma=+1$ signals an occupied
site, whose particle is pushed to the right, and $\sigma=-1$ an empty
site, which moves a hole to the left. The outcome-conditioned
gates thus break detailed balance, together with the reflection and
particle-hole symmetries, which are retained only in combination.
Since the outcome agrees with the occupation with probability
$(1+\eta)/2$, rightward moves dominate by a margin
$\propto\eta=\tanh\tau$, and the averaged dynamics acquires the current
$j(\rho)\propto\tanh(\tau)\,\rho(1-\rho)$ of an asymmetric simple exclusion
process (ASEP), with $j''(\rho)\neq0$. In the classical limit, achieved by $\eta\approx1$, coherences are suppressed and the classical ASEP model is exactly realized. Its fluctuating hydrodynamics is that of
the KPZ equation, $z=3/2$~\cite{KPZ1986,Spohn2014}. 
 At half filling, $j'(1/2)=0$, so the density modes do not
drift and the scaling form~\eqref{eq:Psi} applies without a change of
frame.

In both protocols, the equal-time contribution grows linearly,
$\Vet/T\propto L^{0.995\pm0.004}$ without and
$\propto L^{1.004\pm0.002}$ with feedback [Fig.~\ref{fig:xx}(a)]. \revt{With feedback, the amplitude is larger,} as the gates move charge between the measurements of one time step and the stationary state of the sweep is not the uniform mixture; Eq. (\ref{eq:Vet_weak}) applies without feedback.
The correlation contribution distinguishes the two protocols
[Fig.~\ref{fig:xx}(b)], because it combines the static
charge fluctuations, $\propto L$, with the relaxation time,
$\propto L^z$. Without feedback, $\Vcorr/(f_LT)\propto L^{3.01\pm0.03}$, in
agreement with the diffusive scaling $L^{z+1}=L^3$. With feedback, it
grows markedly slower, \revt{$\Vcorr/T\propto L^{2.51\pm0.03}$}, in
agreement with the KPZ scaling $L^{z+1}=L^{5/2}$.

Accordingly, the time dependence of $\Vcorr$ collapses onto a single
curve versus $T/L^2$ without and versus $T/L^{3/2}$ with feedback
[Figs.~\ref{fig:xx}(c) and~\ref{fig:xx}(d)]. The record thus resolves the
superdiffusive transport generated by the feedback. \revt{At $\tau=5$, the
dynamics is essentially classical.} The regime of weak monitoring, in which
quantum coherences are prominent, is an interesting subject for further
study~\cite{ChahineInPrep}.
% with the same
%second-moment analysis that identified diffusion in the circuit and in
%the XXZ chain.

\subsection{Weakly monitored XXZ chain}
\label{sec:results_xxz}

\begin{figure*}[t]
\centering
\includegraphics[width=\textwidth]{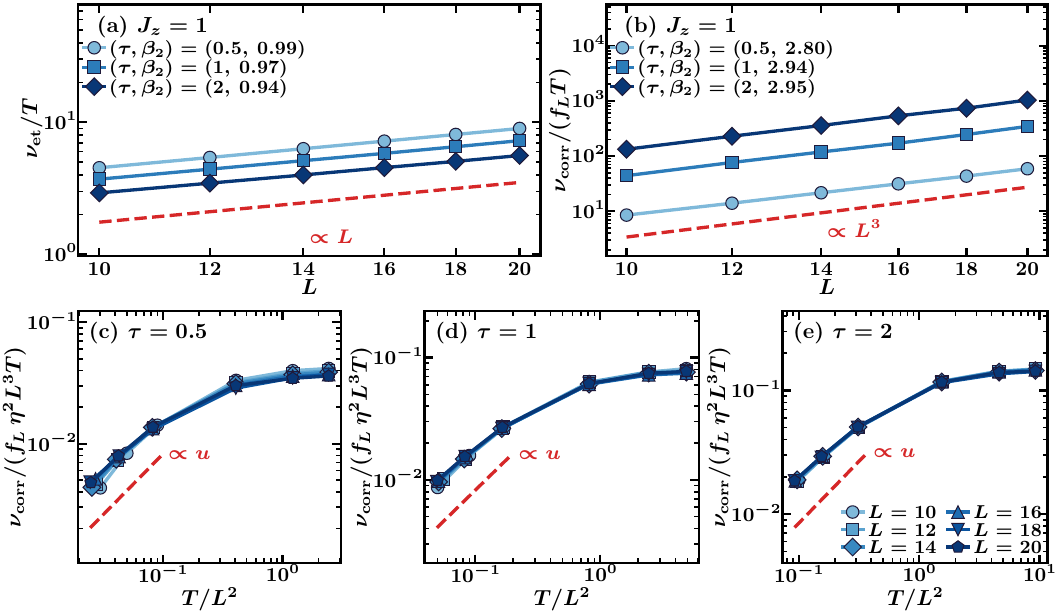}
\caption{%
  \textbf{Record statistics of the weakly monitored XXZ chain.}
  (a)~Equal-time contribution $\Vet/T$ and (b)~rescaled correlation
  contribution $\Vcorr/(f_LT)$, Eq.~\eqref{eq:Vcorr_rescaled}, as
  functions of the system size $L$ for measurement strengths
  $\tau=0.5$, $1$, and $2$, at windows $T\propto L^2$.
  (c)--(e)~Collapse of $\Vcorr/(f_L\,\eta^2L^{3}T)$, with $\eta=\tanh\tau$,
  as a function of $T/L^2$ for (c)~$\tau=0.5$, (d)~$\tau=1$, and
  (e)~$\tau=2$.
  The red dashed lines indicate the scaling $\propto L$ in (a) and the
  diffusive scaling $\propto L^{z+1}=L^3$ in (b), and the short-window
  behavior $\propto u$ in (c)--(e).
  The legends in (a) and (b) give $(\tau,\beta_2)$, where $\beta_2$ is the
  exponent of a power-law fit $\propto L^{\beta_2}$ for $L=10$--$20$.
  The parameters are $J_{xy}=J_z=1$ and $dt=0.5$; the chains have PBCs
  and are at half filling, and the window is $\ell=L/2$. The results are
  averaged over $\sim10^4$ trajectories.
}
\label{fig:xxz}
\end{figure*}

We next add interactions and study the XXZ chain,
\begin{equation}
  \hat H_{\rm XXZ}=\sum_j\Big[J_{xy}\big(\hat S^x_j\hat S^x_{j+1}+\hat S^y_j\hat S^y_{j+1}\big)
  +J_z\,\hat S^z_j\hat S^z_{j+1}\Big],
  \label{eq:H_XXZ}
\end{equation}
and monitor it with the protocol of Sec.~\ref{sec:results_weak}, as in
Ref.~\cite{Yamamoto2025}. We fix $J_{xy}=1$, consider
$J_z\in\{0.5,1,1.5\}$, and simulate chains with PBCs of up to $L=20$
sites. \revt{We use $dt=0.5$ in units of
% [C-27Nov 11] was: "the inverse hopping"
\revc{$1/J_{xy}$} and $\tau\in\{0.5,1,2\}$, from moderately weak to nearly
projective monitoring, and propagate each trajectory with state-vector
simulations based on a Chebyshev expansion of the time-evolution
operator~\cite{Sierant2022,Sierant2025}.}

Without monitoring, spin transport in Eq.~\eqref{eq:H_XXZ} at infinite
temperature and zero magnetization depends sharply on the anisotropy:
% [C-27Nov 14] was: "superdiffusive with KPZ scaling, $z=3/2$, at the isotropic point"; sentence on the higher cumulants added
it is ballistic for $|J_z|<J_{xy}$, \revc{superdiffusive with $z=3/2$}
at the isotropic point $J_z=J_{xy}$, and diffusive for
$J_z>J_{xy}$~\cite{Bertini2021,Ljubotina2019,Takeuchi2025}.
\revc{At the isotropic point, the exponent and the two-point function agree
with KPZ scaling, but the higher cumulants of the transferred
magnetization do not~\cite{Rosenberg2024}.} \revt{Monitoring dephases the
coherent quasiparticle motion behind these regimes: the dephasing in
the $z$ basis breaks the integrability, and thereby removes the
quasiparticles behind the ballistic transport as well as the $SU(2)$
structure behind the \revc{superdiffusion}, which is why both regimes become
diffusive.}
Liouvillian
perturbation theory then yields a classical rate equation with
nearest-neighbor exchange, in which $J_z$ enters only through the energy denominators of the
rates, Eq.~\eqref{eq:golden_rule}. For $L\gg\ell_{\rm coh}$,
Eq.~\eqref{eq:Lcoh}, we therefore expect a diffusive record for every
anisotropy, with $J_z$ and $\tau$ entering only through the transport
coefficient. We focus on the isotropic point $J_z=1$ and discuss
$J_z=0.5$ and $1.5$ in Appendix~\ref{app:xxz}.

\revt{Since every site is measured once per time step, the coherences of
a site are multiplied by $\mathrm{sech}\,\tau$ in every step,
Eq.~\eqref{eq:channel_weak}, i.e., they decay at the rate
$\gamma_\phi=\ln(\cosh\tau)/dt\approx0.24$, $0.87$, and $2.65$ in units
% [C-27Nov 11] was: "of the hopping"
of \revc{$J_{xy}$} for $\tau=0.5$, $1$, and $2$; the rate
$(1-\mathrm{sech}\,\tau)/dt$ of Sec.~\ref{sec:weak} applies to
measurements at random times. The coherence length
% [C-27Nov 11] was: "$\ell_{\rm coh}\sim J/\gamma_\phi\approx4.2$"
\revc{$\ell_{\rm coh}=J_{xy}/\gamma_\phi$}$\,\approx4.2$, $1.2$, and $0.4$ sites,
Eq.~\eqref{eq:Lcoh}, below which charge moves coherently, thus decreases
from a few sites at $\tau=0.5$ to below one site at $\tau=2$.
\revc{Here, $J_{xy}$ is the maximal group velocity of the hopping, so that
$\ell_{\rm coh}$ is the distance covered within the coherence time
$1/\gamma_\phi$.} The
weakest measurements are thus expected to show the largest finite-size
deviations from hydrodynamic scaling.}

The equal-time contribution follows Eq.~\eqref{eq:Vet_weak} for all
$\tau$ and $L$, Fig.~\ref{fig:xxz}(a). It is fixed by the stationary
state, the same uniform mixture for every Hamiltonian, and thus carries
no information on transport.

Transport enters through the correlation contribution. Dividing out
the factor $f_L$ of Eq.~\eqref{eq:C0_exact}, which the fixed particle
number imposes on the static fluctuations, we find
$\Vcorr/(f_LT)\propto L^{2.80}$, $L^{2.94}$, and $L^{2.95}$ for
$\tau=0.5$, $1$, and $2$, Fig.~\ref{fig:xxz}(b). Since
$\Vcorr/T$ is the product of the static fluctuations, $\propto L$, and
the relaxation time, $\propto L^z/D$, this growth is clearly faster
than the $L^{5/2}$ of \revc{superdiffusion with $z=3/2$}. For $\tau=1$ and $2$, the
exponents, $2.94\pm0.02$ and $2.95\pm0.02$, are close to the diffusive
value $3$. The exponents are
stable: they remain unchanged within the errors when the smallest
system size is discarded from the fits.

The exponent at $\tau=0.5$ remains below $3$ because the
slowest density mode is not yet in the hydrodynamic regime. The rate
equation describes a mode of wave number $k$ only for
$k\ell_{\rm coh}\ll1$, and the leading correction to its integrated
autocorrelation function is analytic in $k^2$, i.e., of relative order
$(k\ell_{\rm coh})^2$. For the slowest mode, $k_1=2\pi/L$, and with the
coherence lengths \revt{given above}, this parameter is
\begin{equation}
  \Big(\frac{2\pi\ell_{\rm coh}}{L}\Big)^{2}\approx3,\ 0.2,\ 0.02
  \quad\text{for}\quad\tau=0.5,\ 1,\ 2
  \label{eq:kl_coh}
\end{equation}
at $L=16$. For $\tau=1$ and $2$, the correction is small. For
$\tau=0.5$, the parameter decreases only as $L^{-2}$ and is still
$\approx1.7$ at the largest size, $L=20$, where the half chain spans
only about two coherence lengths: the slowest mode lies inside the
coherent regime at all accessible sizes. The $\tau=0.5$ exponent is thus limited by the
condition $L\gg\ell_{\rm coh}$ of Eq.~\eqref{eq:Lcoh}, and not by the
window length.

Plotting $\Vcorr/(f_L\,\eta^2L^{3}T)$ versus $T/L^2$ collapses the data for all
system sizes onto a single curve for each measurement strength,
Figs.~\ref{fig:xxz}(c)--\ref{fig:xxz}(e); only for $\tau=0.5$ does the
plateau still drift with $L$. As for the circuit, the curve grows linearly for short
windows and saturates for long ones. Since the measurement strength
enters the record only through the prefactor $\eta^2$, which is divided
out, the plateau scales as $1/D$, Eq.~\eqref{eq:Vcorr_ring}. Its
increase with $\tau$ thus shows that $D$ decreases with increasing
measurement strength, the quantum Zeno effect anticipated in
Eq.~\eqref{eq:deltaD}. The same behavior holds for $J_z=0.5$ and $1.5$,
where the unmonitored chain is ballistic and diffusive, respectively
(Appendix~\ref{app:xxz}).

The plateau also provides a quantitative test of the rate
equation of Sec.~\ref{sec:liouvillian}. The exponent $z$ is shared by
every diffusive process, whereas the height of the plateau, i.e., the
transport coefficient, is specific to the rate equation and is predicted
without free parameters.

\revt{The transition rates of Eq.~\eqref{eq:golden_rule} take a
corresponding form in discrete time. A coherence between two
configurations that differ on the two sites of a bond is multiplied by
$s=\mathrm{sech}^2\tau$ and by the phase $e^{i\Delta E\,dt}$ in every
time step, where $\Delta E$ is the difference of their diagonal
energies. Summing the second-order contributions of $\hat H_{\rm od}$
over all time steps gives the transition probability per time step,}
\begin{equation}
  W=|H_{\rm od}\,dt|^2\,\mathrm{Re}\,
  \frac{1+s\,e^{i\Delta E\,dt}}{1-s\,e^{i\Delta E\,dt}},
  \label{eq:W_discrete}
\end{equation}
\revt{with $H_{\rm od}$ the matrix element of $\hat H_{\rm od}$ between the two
configurations. Equation~\eqref{eq:W_discrete} reduces to
Eq.~\eqref{eq:golden_rule} for $s\to e^{-2\gamma dt}$ and $dt\to0$, and
yields the transport coefficient $D^{(0)}$ per time step.}
% Check (18 Nov): for the XX chain (Delta E = 0, H_od = J/2), the exact
% decay rate of the density mode k = 2 pi/L of the averaged dynamics
% (single-particle density matrix, L = 400) gives D = 0.5230, 0.1531,
% 0.0720 for tau = 0.5, 1, 2; Eq. (W_discrete) gives 0.5228, 0.1530,
% 0.0720.

For the XXZ chain, $H_{\rm od}=J_{xy}/2$, and
a hop on the bond $(i,i+1)$ changes the diagonal energy by
$\Delta E=2J_zs_i(s_{i+2}-s_{i-1})\in\{0,\pm J_z\}$, with $s_i=\pm1/2$
the spin at site $i$; at infinite temperature, $\Delta E=0$ and
$\Delta E=\pm J_z$ each occur with probability $1/2$. The prediction
$D^{(0)}$ is the average of the rate~\eqref{eq:W_discrete} over the two
cases. The measured $D$ follows from the plateau,
Eq.~\eqref{eq:Vcorr_ring}; we determine it from $\Vcorr$ at the longest
window for $L=20$, using the diffusive scaling form~\eqref{eq:Psi} to
account for the finite window (Table~\ref{tab:D}). The agreement
improves with $\tau$, as required by
$\delta D/D^{(0)}=\mathcal O(|H_{\rm od}|^2/\gamma_\phi^2)$,
Eq.~\eqref{eq:deltaD}. For $\tau=2$, $D$ and $D^{(0)}$ agree within two
standard errors for all anisotropies, and the dependence on $J_z$ is
reproduced. For $\tau=1$, $D$ lies slightly below $D^{(0)}$ for all
anisotropies. This is the expected sign: the rates depend on the
neighboring sites, the process is not of gradient type, and the average
rate is an upper bound on $D$. For $\tau=0.5$, the suppression of $D$ by
$J_z$ is stronger than in the leading order, with $D/D^{(0)}=0.65$ at
$J_z=1.5$, as expected outside the perturbative regime, where the
slowest mode lies inside the coherent regime.

\begin{table}[t]
\caption{Transport coefficient of the weakly monitored XXZ chain per
time step. $D$ is the value for which the diffusive scaling
form~\eqref{eq:Psi} reproduces $\Vcorr$ at the longest window for $L=20$
(statistical errors in parentheses); $D^{(0)}$ is the prediction of the
rate equation, Eq.~\eqref{eq:W_discrete}.}
\label{tab:D}
\begin{ruledtabular}
\begin{tabular}{ccccc}
$\tau$ & $J_z$ & $D$ & $D^{(0)}$ & $D/D^{(0)}$\\
\hline
0.5 & 0.5 & 0.401(5) & 0.388 & 1.03\\
0.5 & 1 & 0.279(4) & 0.311 & 0.90\\
0.5 & 1.5 & 0.187(2) & 0.287 & 0.65\\
1 & 0.5 & 0.145(2) & 0.148 & 0.98\\
1 & 1 & 0.131(2) & 0.135 & 0.97\\
1 & 1.5 & 0.117(1) & 0.122 & 0.96\\
2 & 0.5 & 0.0726(9) & 0.0718 & 1.01\\
2 & 1 & 0.0711(8) & 0.0713 & 1.00\\
2 & 1.5 & 0.0690(8) & 0.0705 & 0.98\\
\end{tabular}
\end{ruledtabular}
\end{table}

Taken together, within the accessible sizes monitoring removes the
distinction between the ballistic, superdiffusive, and diffusive regimes
of the integrable chain: for all three anisotropies, the record is
consistent with diffusion.
%%%%%%%%%%%%%%%%%%%%%%%%%%%%%%%%%%%%%%%%%%%%%%%%%%%%%%%%%%%%%%%%%%%%%%%%%%%

\subsection{Weakly monitored Fredkin chain}
\label{sec:results_fredkin}

\begin{figure*}[t]
\centering
\includegraphics[width=\textwidth]{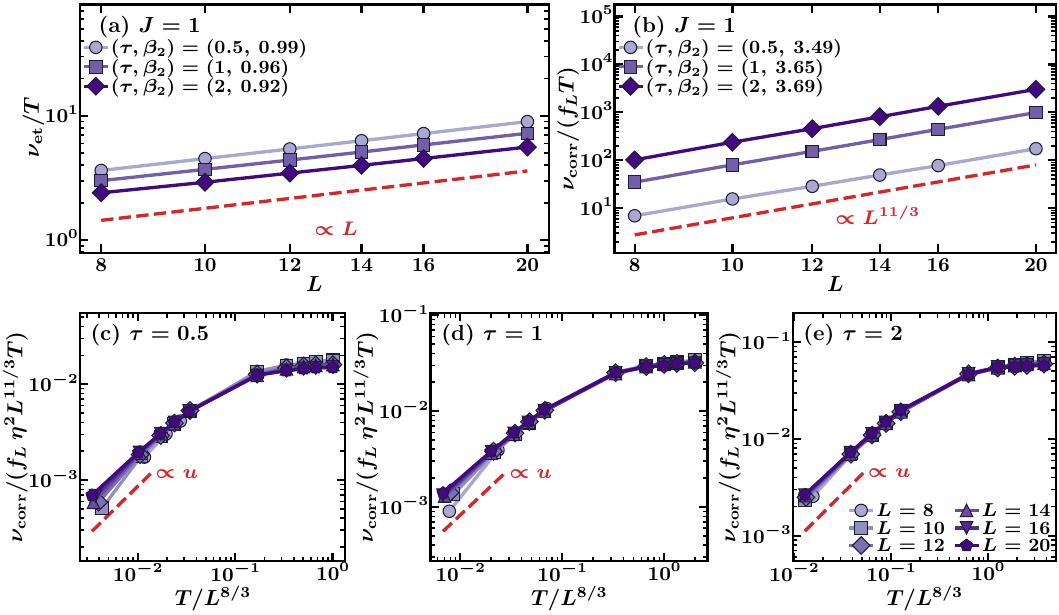}
\caption{%
  \textbf{Record statistics of the weakly monitored Fredkin chain.}
  (a)~Equal-time contribution $\Vet/T$ and (b)~rescaled correlation
  contribution $\Vcorr/(f_LT)$, Eq.~\eqref{eq:Vcorr_rescaled}, as
  functions of the system size $L$ for measurement strengths
  $\tau=0.5$, $1$, and $2$, at windows $T\propto L^{8/3}$.
  (c)--(e)~Collapse of $\Vcorr/(f_L\,\eta^2L^{11/3}T)$ as a function of
  $T/L^{8/3}$, i.e., with $z=8/3$, for (c)~$\tau=0.5$, (d)~$\tau=1$, and
  (e)~$\tau=2$.
  The red dashed lines indicate the scaling $\propto L$ in (a) and
  $\propto L^{z+1}=L^{11/3}$ for $z=8/3$ in (b), and the short-window
  behavior $\propto u$ in (c)--(e).
  The legends in (a) and (b) give $(\tau,\beta_2)$, where $\beta_2$ is the
  exponent of a power-law fit $\propto L^{\beta_2}$.
  The parameters are $J=1$ and $dt=0.5$; the chains have PBCs and are at
  half filling, and the window is $\ell=L/2$. The results are averaged
  over $\sim10^4$ trajectories.
}
\label{fig:fredkin}
\end{figure*}

Finally, we consider the Fredkin chain,
\begin{equation}
  \hat H_{\rm F}=J\sum_j\Big[\hat P^{\uparrow}_j\,\frac{1-\widehat{\rm SWAP}_{j+1,j+2}}{2}
  +\frac{1-\widehat{\rm SWAP}_{j,j+1}}{2}\,\hat P^{\downarrow}_{j+2}\Big],
  \label{eq:H_Fredkin}
\end{equation}
where $\hat P^{\uparrow(\downarrow)}_j$ projects site $j$ onto an up (down)
spin. An exchange across a bond is allowed only if its left neighbor is up or
its right neighbor is down. This kinetic constraint conserves
the charge but slows its spreading below diffusion. Early numerics
suggested $z\simeq8/3$~\cite{Singh2021}; the more recent bound
$z\ge5/2$~\cite{McCarthy2025} comes with numerical estimates slightly
above $5/2$, so the precise value remains open.
\revt{We monitor it with the same protocol, time step, measurement
strengths, and numerical method as the XXZ chain
(Sec.~\ref{sec:results_xxz}).}

In the monitored chain, the off-diagonal part of
Eq.~\eqref{eq:H_Fredkin} generates exactly the constrained exchanges, so
the classical generator $W$ of Sec.~\ref{sec:liouvillian} is a stochastic
Fredkin process whose rates depend on the configuration through the
diagonal part. The record should therefore inherit the exponent $z$ of the
classical Fredkin dynamics. We examine this for $J=1$, $L=8$--$20$
with PBCs, and $\tau=0.5$, $1$, and $2$ (Fig.~\ref{fig:fredkin}).

As for the XXZ chain, the equal-time contribution follows
Eq.~\eqref{eq:Vet_weak}, Fig.~\ref{fig:fredkin}(a): it is fixed by the
stationary state, which does not depend on the Hamiltonian, and carries no
information on transport. The correlation contribution does. It is the
product of the static charge fluctuations, $\propto Lf_L$ at fixed
particle number, and their relaxation time, $\propto L^z/D$, so that
$\Vcorr/(f_LT)\propto L^{z+1}$, Eq.~\eqref{eq:Vcorr_rescaled}. We find
$L^{3.49\pm0.02}$, $L^{3.65\pm0.02}$, and $L^{3.69\pm0.02}$ for
$\tau=0.5$, $1$, and $2$, Fig.~\ref{fig:fredkin}(b), markedly faster than
the diffusive $L^3$ and corresponding to $z\approx2.49$, $2.65$, and
$2.69$.

For $\tau=1$ and $2$, the record is thus subdiffusive with $z$ between
$5/2$ and $8/3$: the fitted exponents lie clearly above the bound and
close to $8/3$. The
weakest measurement, $\tau=0.5$, again shows the lowest exponent, which
lies at the bound. As for the XXZ chain (Sec.~\ref{sec:results_xxz}), we
attribute this to its larger coherence length
$\ell_{\rm coh}\sim J/\gamma_\phi$, Eq.~\eqref{eq:Lcoh}: weak dephasing
keeps the accessible sizes closer to the coherent regime.

Since the fitted exponents for $\tau=1$ and $2$ are close to
$z=8/3$, we use this value for the collapse. Plotting
$\Vcorr/(f_L\,\eta^2L^{11/3}T)$ versus $T/L^{8/3}$ brings
the data for all $L$ close to a single curve for each $\tau$,
Figs.~\ref{fig:fredkin}(c)--\ref{fig:fredkin}(e). The collapse does not
determine $z$ more precisely than the fits. The plateau rises with $\tau$, as for the XXZ chain:
stronger measurements suppress the transport coefficient, the quantum
Zeno effect.

Taken together, the kinetic constraints survive the monitoring: the
record is subdiffusive, with $z$ set by the constraints of the
Hamiltonian.

\section{Discussion and outlook}
\label{sec:discussion}
%%%%%%%%%%%%%%%%%%%%%%%%%%%%%%%%%%%%%%%%%%%%%%%%%%%%%%%%%%%%%%%%%%%%%%%%%%%

We have shown that the statistics of the measurement record provide a
postselection-free probe of transport in monitored quantum many-body
dynamics. Every moment of the record is linear in the trajectory-averaged
state. Grouping its contributions by coinciding times separates a local
part, fixed by the stationary state and by the readout, from an
all-distinct-time part, which encodes the
dynamics. The record correlator further decomposes into the correlator of
an emergent classical rate equation and a quantum correction, which
renormalizes the transport coefficient but, for $L\gg\ell_{\rm coh}$,
leaves the dynamical exponent unchanged. The universal nature of the
record originates from the conservation law: only the conserved charge
survives the dephasing by the measurements, and its slow modes
% [C-27Nov 1] was: "enable the record to grow as $L^z$"
\revc{relax on the time $L^z/D$}. The variance therefore obeys a
universal scaling form in $u=DT/L^z$, whose collapse determines $z$ and
whose asymptotics for $u\gg1$ determine $D$. We have confirmed these
predictions in four setups. In $U(1)$-symmetric
random circuits, the record agrees with exact averages up to the
fourth cumulant. In the weakly monitored XXZ chain,
the record is diffusive for all anisotropies, with a transport coefficient
that decreases with the measurement strength. In the weakly monitored
Fredkin chain, it inherits the subdiffusive exponent of the kinetically
constrained dynamics. In the monitored free fermion chain, finally, the
record is diffusive without feedback and superdiffusive with feedback,
whose outcome-conditioned hopping generates an asymmetric exclusion
process, consistent with the KPZ scaling form.

These results determine several recent observations in a common framework.
Reference~\cite{Yamamoto2025} reported an anomalous growth of the
variance of the number of quantum jumps with system size in monitored
chains.
% [C-27Nov 2] replaces the three sentences "For free fermions, the same authors ... (Table~\ref{tab:D})."
\revc{Counting quantum jumps is a Poisson sampling of the local charge
(Appendix~\ref{app:protocols}), and this growth is the hydrodynamic
contribution $\propto L^{z+1}T$. For hopping chains without kinetic
constraints or feedback, $z=2$ at any measurement strength once
$L\gg\ell_{\rm coh}$, with and without interactions; at smaller sizes, the
fitted exponent lies below $3$, Eq.~\eqref{eq:kl_coh}.} \revt{Reference~\cite{Gunawardana2026} reported a ballistic-to-diffusive transition of the trajectory-averaged magnetization in the monitored XXZ chain at a finite measurement rate. Since this observable is linear in the averaged state, Eq.~\eqref{eq:Lcoh} instead predicts a crossover at $L\sim\ell_{\rm coh}$ and no transition at finite rate.} Full counting statistics of transferred
magnetization have been measured on superconducting
processors~\cite{Rosenberg2024} and in quantum gas
microscopes~\cite{Wei2022} to identify the transport class; the record
accesses the same dynamical exponents in monitored dynamics, without
postselection, and with the shot noise separated exactly from the
hydrodynamic part. Finally, we note that our results are complementary
to the studies of monitored fluctuating
hydrodynamics~\cite{Gopalakrishnan2025MFH} and of charge
learnability~\cite{Agrawal2022,Barratt2022,Agrawal2024}. While those
works characterize individual trajectories through quantities that are
nonlinear in the record, the moments considered here are averaged over
trajectories and probe the transport properties of the averaged
dynamics.

Further, as highlighted, a central advantage of the
measurement record is that it circumvents the postselection problem.
Since all moments of the record are linear in the trajectory-averaged
state, they follow directly from the outcomes of independent trajectories,
without postselection, state tomography, or classical simulation of the
trajectories. The required ingredients, unitary gates combined with
mid-circuit measurements of local qubits, are available in
monitored-circuit experiments on superconducting~\cite{Koh2023,GoogleMIPT2023}
and trapped-ion~\cite{Noel2022,Agrawal2024} processors, including
$U(1)$-symmetric circuits~\cite{Agrawal2024}. The statistical cost
is modest: the relative error of the variance from \revc{$N_{\rm traj}$} trajectories is
\revc{$\simeq\sqrt{2/N_{\rm traj}}$}, independently of the system size
(Sec.~\ref{sec:results}). For the $U(1)$ circuit with $L=40$ qubits, a
precision of $10\%$ ($1\%$) on $\Vcorr$ thus requires about
$2\times10^2$ ($2\times10^4$) trajectories, each of $T\gtrsim L^2/D$
time steps. \revt{This count assumes that the charge is conserved:
charge-violating errors, such as qubit relaxation, cut off the
hydrodynamic growth unless their rate per site and time step stays below
the slowest relaxation rate, $D\pi^2/L^2\approx3\times10^{-3}$ for
$L=40$ (Sec.~\ref{sec:spectral}).} A readout error that flips each outcome independently with
probability $\varepsilon$ multiplies $\Vcorr$ by $(1-2\varepsilon)^2$ and
otherwise adds only to the equal-time contribution; it changes neither
the exponents nor, to leading order, the required number of
trajectories. This makes the transport
properties of monitored quantum matter directly accessible in present-day
experiments.

Our results open several directions:
\begin{itemize}[leftmargin=*,itemsep=2pt]
  \item \textit{Learnability and large deviations.} The moments of the
    record are insensitive to measurement-induced entanglement
    transitions~\cite{Li2018,Li2019,Skinner2019,Bao2020,Jian2020,Nahum2021},
    whereas nonlinear functionals of the record detect charge sharpening
    and its learnability
    transition~\cite{Agrawal2022,Barratt2022,Barratt2022b,Agrawal2024}. How
    the time scale of charge learning relates to the hydrodynamic time
    $L^z/D$, and how the full distribution of the record follows from
    macroscopic fluctuation theory~\cite{Bertini2015,Derrida2007}
    % [C-27Nov 4] added: restriction, since the new appendix gives it for the circuit
    \revc{beyond the exclusion process (Appendix~\ref{app:mft})}, remain
    open.
  \item \textit{Other record statistics.} The statistics of large
    space-time records~\cite{Cech2025,Cech2025PRL,Yamamoto2026WTD} are likewise determined by the
    averaged dynamics and could be treated within the same framework.
  \item \textit{Coherent regime.} For system sizes below
    $\ell_{\rm coh}$, the classical rate equation no longer applies, and
    the quantum correction becomes of order unity. How the record crosses over from coherent dynamics, e.g.,
    ballistic transport in free-fermion chains, to the hydrodynamic regime
    at $L\simeq\ell_{\rm coh}$ remains to be explored.
  \item \textit{Noise.} Charge-violating noise at rate $\Gamma$, such as
    energy relaxation in qubit platforms, gives the density modes a finite
    lifetime of order $1/\Gamma$ and thereby introduces the second
    scaling variable $\Gamma T$. How the scaling forms of the record cross
    over in its presence, and whether the record can serve to characterize
    such noise in quantum processors, remains open.
  \item \textit{Further symmetries and dimensions.} Dipole conservation,
    non-Abelian symmetries such as $SU(2)$, for which a strongly coupled
    monitored fixed point has been predicted~\cite{Gopalakrishnan2025MFH},
    and higher dimensions give rise to distinct transport classes, which
    the cumulant exponents of the record are well suited to resolve.
\end{itemize}
Measurement records thus provide a practical route to the dynamical
universality classes of monitored quantum matter.

\textit{Note added.}---While completing this manuscript, we became
aware of Ref.~\cite{Yamamoto2026Exact}, which derives the exact dynamic
scaling of the quantum-jump statistics of monitored free fermions. \revt{Their
jump count records $n=(1+\sigma)/2$ at rate $\gamma$, and their dephasing gives
$D=2J^2/\gamma$ for hopping amplitude $J$. Equations~\eqref{eq:campbell},
\eqref{eq:Psi}, and~\eqref{eq:Vcorr_ring} then give
$\gamma^2\cdot\tfrac14\cdot L^3T/(96D)=\gamma^3L^3T/768$ for the half chain
with PBCs and $L\to\infty$, which is their long-time result, and our scaling
function $\Psi_2$ with PBCs coincides with theirs.}
% SA-fix: draft.tex (outlook item i) proposed that quantum corrections
% become O(1) near the MIPT. Record moments are linear in rho and do not
% detect the MIPT; the classical description breaks down for
% L < ell_coh, Eq. (Lcoh).

%%%%%%%%%%%%%%%%%%%%%%%%%%%%%%%%%%%%%%%%%%%%%%%%%%%%%%%%%%%%%%%%%%%%%%%%%%%
\begin{acknowledgments}
S.A. acknowledges support from the Alexander von Humboldt Foundation
through a Humboldt Postdoctoral Fellowship. M.\,B. acknowledges support from the Austrian Science Fund (FWF)
quantA Cluster of Excellence.  K.\,C. and M.\,B. acknowledge
support from the Deutsche Forschungsgemeinschaft (DFG, German Research
Foundation) under DFG Collaborative Research Center (CRC) 183, Project
No.~277101999, project B01. Our numerical
simulations were performed on the RAMSES cluster at RRZK Cologne.
\revt{No AI tools were used for the initial project concept. Claude Fable 5.2 and Claude Opus 5.5 were used to polish the text, to optimize numerical codes and to analyze the written manuscript. All results were verified by the authors.}
\end{acknowledgments}

% [C-29Nov 1] data availability; Zenodo DOI reserved (record 24658708)
\revc{\textit{Data availability.}---The data shown in the figures, together with
scripts to plot them, are openly available on Zenodo~\cite{Zenodo2026data}.}

%%%%%%%%%%%%%%%%%%%%%%%%%%%%%%%%%%%%%%%%%%%%%%%%%%%%%%%%%%%%%%%%%%%%%%%%%%%
\appendix

\section{Counting statistics for other measurement protocols}
\label{app:protocols}

The decomposition of Eqs.~\eqref{eq:VarS_final} and~\eqref{eq:V_def}
relies on only two properties: the measurement pattern is independent
of the state and of the outcomes, and the outcomes satisfy $q^2=1$.
Here we derive the corresponding expressions for projective
measurements at random times and for weak measurements.

\pheading{Projective measurements at random times}
If each site is measured at random times with rate $\gamma$, the
measurement pattern is a Poisson point process, which follows from the
Bernoulli process of the main text in the limit $\delta t\to0$ with
$p=\gamma\,\delta t$. In this limit,
$\ell\,p(1-p)\,T/\delta t\to\gamma\,\ell T$, the static term
$p^2\mathcal C_\ell(0)\,T/\delta t$ vanishes, and the double sum over distinct
time steps becomes a double integral,
\begin{align}
  \Vet&=\gamma\,\ell T,\nonumber\\
  \Vcorr&=\gamma^2\!\int_0^T\!\!dt\,dt'\!\sum_{x,x'<\ell}C(x-x',t-t').
  \label{eq:campbell}
\end{align}
This is Campbell's theorem for a homogeneous Poisson
process~\cite{DaleyVereJones2003}. The correlator $C$ is evaluated with
the master equation~\eqref{eq:QME} at rate $\gamma$.

\pheading{Weak measurements}
For weak measurements of strength $\tau$ applied to every site in every
time step, the measurement pattern is deterministic, $b_{x,t}=1$, and all
randomness resides in the outcomes. With
$\hat K_{q,x}=(2\cosh\tau)^{-1/2}e^{\tau q\hat O_x/2}$, the Born probability of
the outcome $q=\pm1$ is
\begin{equation}
  P(q)=\tr\big[\hat K_{q,x}\hat\rho\hat K_{q,x}\big]
  =\tfrac12\big[1+q\,\eta\,\tr(\hat O_x\hat\rho)\big],
  \qquad\eta=\tanh\tau ,
\end{equation}
so that $\E[q]=\eta\,\bar\sigma$ with $\bar\sigma=\tr(\hat O_x\hat\rho_{\rm ss})$,
and $\Var(q)=1-\eta^2\bar\sigma^2$ because $q^2=1$. For two distinct points,
each recorded outcome acts through the outcome-weighted map
$\mathcal M_x=\eta\cdot\tfrac12\{\hat O_x,\cdot\,\}$ of Eq.~\eqref{eq:M_weak},
while the measurements in between act through the partial dephasing of
Eq.~\eqref{eq:channel_weak}. For two sites in the same time step,
$\tr[\mathcal M_{x'}\mathcal M_x(\hat\rho)]=\eta^2\tr(\hat O_x\hat O_{x'}\hat\rho)$;
for different time steps, the derivation of Sec.~\ref{sec:moments}
applies, with $\xi$ the product of the unitary steps and of the
partial dephasing of Eq.~\eqref{eq:channel_weak}, which multiplies the
coherences of each site by $\mathrm{sech}\,\tau$ per time step, i.e.,
$\gamma_\phi=\ln(\cosh\tau)/\delta t$. Hence
$\mathrm{Cov}(q,q')=\eta^2C_\sigma(x-x',t-t')$, where $C_\sigma$ is the
connected correlator of $\sigma_x=2n_x-1$ in the averaged dynamics. Summing
over all pairs of points as in the main text, we obtain
\begin{align}
  \Vet&=T\big[\ell\,(1-\eta^2)+\eta^2\,\mathcal C_\ell(0)\big],\nonumber\\
  \Vcorr&=\eta^2\sum_{t\neq t'}\mathcal C_\ell(t-t'),
  \label{eq:V_weak}
\end{align}
where $T$ counts time steps and $\mathcal C_\ell$ is the charge
autocorrelation function in units of $\sigma$. Equation~\eqref{eq:V_weak}
follows from Eq.~\eqref{eq:V_def} upon replacing $p\to\eta$ and
$p(1-p)\to1-\eta^2$. In the projective limit $\tau\to\infty$, $\eta\to1$, and
it reduces to Eq.~\eqref{eq:V_def} with $p=1$. For weak measurements,
$\eta\ll1$, the local contribution is dominated by $\ell T$, whereas the
hydrodynamic contribution is suppressed by $\eta^2\simeq\tau^2$. The spectral
representation and the scaling form of Sec.~\ref{sec:variance} carry
over with $p^2\to\eta^2$, and the transport coefficient
$D\propto|H_{\rm od}|^2/\gamma_\phi$ is set by the same dephasing rate.

\section{Rectangular-window form and mode weights}
\label{app:rect}

In Eq.~\eqref{eq:V_def}, a given separation $\tau=t'-t\neq0$ occurs for
$T-|\tau|$ pairs of time steps in the window, so that
$\sum_{t\neq t'}G(t'-t)=\sum_{0<|\tau|<T}(T-|\tau|)\,G(\tau)$ for any function
$G$. Replacing the sum by an integral yields
Eq.~\eqref{eq:rectangular_window}. The triangular weight is the Fourier
transform of $T^2\,\mathrm{sinc}^2(\omega T/2)$,
\begin{equation}
  \int_{-T}^{T}\!d\tau\,(T-|\tau|)\,e^{-i\omega\tau}
  =\frac{4\sin^2(\omega T/2)}{\omega^2}
  =T^2\,\mathrm{sinc}^2\!\Big(\frac{\omega T}{2}\Big),
\end{equation}
and inserting it into Eq.~\eqref{eq:WK} gives
Eq.~\eqref{eq:spectral_form}. For a Lorentzian,
$S(k,\omega)=2\chi\lambda/(\omega^2+\lambda^2)$ with $\lambda=Dk^z$, the frequency
integral equals the time integral of a single exponential,
$2\int_0^Td\tau\,(T-\tau)e^{-\lambda\tau}=2T/\lambda-2(1-e^{-\lambda T})/\lambda^2$, which gives
$g(x)=2(x-1+e^{-x})/x^2$ in Eq.~\eqref{eq:g_def}. For general $\mathcal F$,
$\mathrm{sinc}^2(sx/2)\to(2\pi/x)\,\delta(s)$ for $x\to\infty$, so that
$g(x)\simeq\mathcal F(0)/x$.

For a chain of length $L$ with open boundaries, the density modes are
$\phi_m(x)=\sqrt{2/L}\cos(m\pi x/L)$, $m=1,2,\dots$, and their overlap with
the half chain is $v_{k_m}=\sqrt{2/L}\,(L/m\pi)\sin(m\pi/2)$. Only odd $m$
therefore contribute, with $\chi v_{k_m}^2=2\chi L/(m\pi)^2$. Using
$\sum_{m\,{\rm odd}}m^{-2}=\pi^2/8$, we obtain $\mathcal C_\ell(0)=\chi L/4$ and
hence $\chi v_{k_m}^2=8\,\mathcal C_\ell(0)/(m\pi)^2$. The long-time amplitude follows from
$\sum_{m\,{\rm odd}}m^{-4}=\pi^4/96$, which gives $c_2=1/6$ for the
Lorentzian, $\mathcal F(0)=2$.

For PBCs, the density modes are the plane waves
$\phi_{\pm m}(x)=e^{\pm ik_mx}/\sqrt L$ with $k_m=2\pi m/L$, $m=1,2,\dots$.
Their overlap with one half of the chain is
$|v_{k_m}|^2=\sin^2(k_mL/4)/[L\sin^2(k_m/2)]$, which vanishes for even $m$
and equals $L/(m\pi)^2$ for odd $m$ and $k_m\ll1$. Combining $\pm k_m$
gives $\chi(|v_{k_m}|^2+|v_{-k_m}|^2)=2\chi L/(m\pi)^2$, i.e., the same
weights as for OBCs, and the same $\mathcal C_\ell(0)$. The wave numbers,
however, are twice as large, so that every mode relaxes at the rate
$D(2m\pi/L)^z$. The scaling function of Eq.~\eqref{eq:Psi} therefore
holds with $u\to2^zu$, and the long-window amplitude becomes
$c_z^{\rm PBC}=2^{-z}c_z$, Eq.~\eqref{eq:Vcorr_ring}.

\section{Linked-cluster expansion of the cumulants}
\label{app:cumulants}

In this Appendix, we provide the derivations of the results of
Sec.~\ref{sec:cumulants}: the linked-cluster
expansions~\eqref{eq:linked_general} and~\eqref{eq:linked_cluster}, the scaling
form~\eqref{eq:kappa_long} of the all-distinct contribution, and the
relation~\eqref{eq:shot_removal} for Bernoulli sampling.

We start with the linked-cluster expansion. Conditioned on the history
of the measured density, the measurement events form a Poisson process
of rate $\gamma$, and the recorded charge $S=\sum_eq(\mathsf r_e)$ is a
Poisson sum. Its conditional cumulant generating function follows from
Campbell's theorem,
\begin{equation}
  \ln\E\big[e^{\lambda S}\,\big|\,q\big]
  =\gamma\int_Rd\mathsf r\,\big(e^{\lambda q(\mathsf r)}-1\big),
\end{equation}
so that the conditional cumulants are
$\kappa_n(S\,|\,q)=\gamma\int_Rd\mathsf r\,q(\mathsf r)^n$. The law of total
cumulance expresses the cumulants of $S$ through joint cumulants of the
conditional ones,
\begin{equation}
  \kappa_m(S)=\sum_\pi\kappa\big(\kappa_{n_1}(S\,|\,q),\dots,\kappa_{n_k}(S\,|\,q)\big),
\end{equation}
where $\pi$ runs over the set partitions of $\{1,\dots,m\}$ into $k$ blocks
of sizes $n_1,\dots,n_k$. Inserting $\kappa_n(S\,|\,q)$ and using the
multilinearity of the joint cumulants yields Eq.~\eqref{eq:bell}.

The number of set partitions with given block sizes is
$m!/\big(\prod_jn_j!\prod_r\mu_r!\big)$, where $\mu_r$ is the number of
blocks of size $r$. For $m=2$, the partitions are $\{12\}$ and
$\{1\}\{2\}$. For $m=3$, they are the single block, the three partitions
of type $\{12\}\{3\}$, and $\{1\}\{2\}\{3\}$. For $m=4$, they are the
single block, the four partitions of type $\{123\}\{4\}$, the three of
type $\{12\}\{34\}$, the six of type $\{12\}\{3\}\{4\}$, and
$\{1\}\{2\}\{3\}\{4\}$. A single block contributes the moment
$\langle q^m\rangle$. This gives Eq.~\eqref{eq:linked_general}, valid for
arbitrary outcomes $q$.

For binary outcomes, $q=\pm1$, we have $q^n=q$ for odd $n$ and $q^n=1$
for even $n$. A joint cumulant of two or more variables vanishes if one
of them is constant, so that a partition contributes only if all its
blocks are odd or if it consists of a single block. For $m=3$, the
three partitions of type $\{12\}\{3\}$ therefore vanish, and
$\langle q^3\rangle=\bar q$. For $m=4$, the partitions of type
$\{12\}\{34\}$ and $\{12\}\{3\}\{4\}$ vanish, each of the four
partitions of type $\{123\}\{4\}$ yields $\kappa(q_1^3,q_2)=C_2$, and
$\langle q^4\rangle=1$. Equation~\eqref{eq:linked_general} thus reduces
to Eq.~\eqref{eq:linked_cluster}.

We now turn to the scaling of the all-distinct contribution,
Eq.~\eqref{eq:kappa_corr}. We write $\mathsf r_i=(x_i,t_i)$ with
$x_i\in[0,\ell]$ and $t_i\in[0,T]$, set $\ell=L/2$, and measure time in
units of $1/D$. The substitution $x_i=Ly_i$, $t_i=L^zs_i$ produces the
Jacobian $L^{m(1+z)}$, and Eq.~\eqref{eq:dynscal} with $b=L$ gives
$C_m(Ly_i,L^zs_i)=L^{-x_m}C_m(y_i,s_i)$. This is
Eq.~\eqref{eq:kappa_rescaled}, with
\begin{equation}
  \mathcal I_m(u)=\int_{[0,1/2]^m}\!d^my\int_{[0,u]^m}\!d^ms\;C_m(y_i,s_i).
\end{equation}
For $u\ll1$, the charge in the window is frozen during the record, and
$\mathcal I_m(u)\simeq u^m\!\int\!d^my\,C_m(y_i,0)\equiv A_mu^m$. For $u\gg1$, the
integrand decays in all $m-1$ relative times, and the integral over the
remaining overall time yields $\mathcal I_m(u)\simeq B_mu$. With $x_m=m-1$,
we obtain
$\kappa_m^{\rm corr}\propto L^{m(1+z)-(m-1)}\,T/L^z=L^{z(m-1)+1}T$, i.e.,
Eq.~\eqref{eq:kappa_long}. The same argument, applied to the local
terms with $k$ distinct points, yields Eq.~\eqref{eq:X_scaling}.
Inserting $\kappa_m^{\rm corr}=\gamma^mLT^mF_m(u)$ into the ratio of the
cumulants gives $L^{1-m/2}F_m(u)/F_2(u)^{m/2}$, and, with
$F_m(u)\simeq B_mu^{1-m}$ for $u\gg1$,
\begin{equation}
  \frac{\kappa_m^{\rm corr}}{(\kappa_2^{\rm corr})^{m/2}}
  \simeq\frac{B_m}{B_2^{m/2}}\,\big(L\,u\big)^{1-m/2},
\end{equation}
which is Eq.~\eqref{eq:ratios}.

Finally, we consider the Bernoulli sampling of the circuit. Conditioned
on the occupation history, each of the $V=\ell T$ space-time points of
the window is measured independently with probability $p$. We denote by
$n_\pm$ the numbers of points with $q=\pm1$ and by $Q=n_+-n_-$ the
record at $p=1$. The conditional cumulant generating function then
reads
\begin{align}
  \ln\E\big[e^{\lambda S}\,\big|\,\{n\}\big]
  &=n_+\varphi(\lambda)+n_-\varphi(-\lambda)\nonumber\\
  &=V\,\varphi_+(\lambda)+Q\,\varphi_-(\lambda),
\end{align}
where $\varphi(\lambda)=\ln(1-p+pe^\lambda)=\sum_kb_k\lambda^k/k!$ generates the
Bernoulli cumulants $b_k$, and $\varphi_+$ and $\varphi_-$ are its even
and odd parts. Averaging over the histories gives
$K_S(\lambda)=V\,\varphi_+(\lambda)+K_Q\big(\varphi_-(\lambda)\big)$, with $K_Q$ the
cumulant generating function of $Q$. Expanding
$\varphi_-(\lambda)=p\lambda+b_3\lambda^3/6+\dots$ and
$\varphi_+(\lambda)=b_2\lambda^2/2+b_4\lambda^4/24+\dots$ and collecting
the powers of $\lambda$, we arrive at Eq.~\eqref{eq:shot_removal}.

\section{Exact record correlations of the averaged $U(1)$ circuit}
\label{app:exactSEP}

Here we derive Eqs.~\eqref{eq:C_exact_diff}
and~\eqref{eq:C_exact_eq} in the notation of
Sec.~\ref{sec:liouvillian}, and obtain the transport coefficient
$D=1/2$.

The average of a gate on the bond $(x,x+1)$ maps diagonal operators to
diagonal operators (Sec.~\ref{sec:decomposition}), so that
$\Poff\,\xi_{t,t'}\Pdiag=0$ and $\E_{\rm qu}=0$. It leaves a
configuration $\boldsymbol\sigma$ unchanged if the two sites of the bond
are equally occupied, and otherwise replaces it by the equal mixture of
$\boldsymbol\sigma$ and the configuration with the two occupations
swapped. On the probabilities $p_{\boldsymbol\sigma}$, it thus acts as the
stochastic matrix $\tfrac12(1+\mathcal S_{x,x+1})$, where
$\mathcal S_{x,x+1}$ swaps the occupations of the two sites. The measurement channels $\Dcal_x$ leave
diagonal operators unchanged. The diagonal block of the averaged
channel between the time steps $t<t'$ is therefore
\begin{align}
  \Pdiag\,\xi_{t,t'}\Pdiag&=\mathcal W_{t\to t'}\equiv\mathcal W_{t'}\cdots\mathcal W_{t+1},\nonumber\\
  \mathcal W_s&=\prod_{x\in\text{layer }s}\tfrac12\big(1+\mathcal S_{x,x+1}\big),
  \label{eq:W_circuit}
\end{align}
which replaces the classical propagator $e^{W\Delta t}$ in
Eq.~\eqref{eq:classical_limit}: the averaged circuit is a brickwork
symmetric exclusion process for every $p$. With
$\sigma_x=2n_x-1$ and $\delta n_x=n_x-\rho$, the connected correlator of
the outcomes at $(x,t)$ and $(x',t')$ is
\begin{equation}
  C(x,t;x',t')=4\sum_{\boldsymbol\sigma,\boldsymbol\sigma'}\delta n_{x'}(\boldsymbol\sigma')
  \big[\mathcal W_{t\to t'}\big]_{\boldsymbol\sigma'\boldsymbol\sigma}\,
  \delta n_x(\boldsymbol\sigma)\,p_{\boldsymbol\sigma},
  \label{eq:C_circuit}
\end{equation}
with $p_{\boldsymbol\sigma}$ the uniform distribution over all
configurations with $N$ particles.

The propagator $\mathcal W_{t\to t'}$ acts on all $\binom LN$
configurations, but Eq.~\eqref{eq:C_circuit} requires only the mean
occupations. These obey a closed linear equation, since a swap with
probability $1/2$ replaces the two occupations of a bond by their mean,
whatever the configuration,
\begin{equation}
  \sum_{\boldsymbol\sigma'}n_{x'}(\boldsymbol\sigma')
  \big[\tfrac12(1+\mathcal S_{x,x+1})\big]_{\boldsymbol\sigma'\boldsymbol\sigma}
  =\sum_y[G_x]_{x'y}\,n_y(\boldsymbol\sigma),
\end{equation}
where the $L\times L$ matrix $G_x$ equals
$\tfrac12\big(\begin{smallmatrix}1&1\\1&1\end{smallmatrix}\big)$ on the
sites $x,x+1$ and the identity elsewhere. Applying this relation layer
by layer gives
\begin{equation}
  \sum_{\boldsymbol\sigma'}n_{x'}(\boldsymbol\sigma')\big[\mathcal W_{t\to t'}\big]_{\boldsymbol\sigma'\boldsymbol\sigma}
  =\big[M_{t\to t'}\,\mathbf n(\boldsymbol\sigma)\big]_{x'},
  \label{eq:M_def}
\end{equation}
with $M_{t\to t'}=M_{t'}\cdots M_{t+1}$ and
$M_s=\prod_{x\in\text{layer }s}G_x$. The remaining sum over
$\boldsymbol\sigma$ in Eq.~\eqref{eq:C_circuit} is the static covariance
matrix
$[C_0]_{yx}=\rho(1-\rho)f_L(\delta_{xy}-1/L)$, so that
\begin{equation}
  C(x,t;x',t')=4\big[M_{t\to t'}C_0\big]_{x'x}.
  \label{eq:C_MC0}
\end{equation}
By Eq.~\eqref{eq:V_def}, two distinct time steps contribute
$C_Z(t,t')\equiv\mathrm{Cov}[Z(t),Z(t')]=p^2\sum_{x,x'<\ell}C(x,t;x',t')$,
which with Eq.~\eqref{eq:C_MC0} and the indicator vector $\mathbf v$ of
the window is Eq.~\eqref{eq:C_exact_diff}. At equal times, two
different sites contribute $4p^2[C_0]_{xx'}$ in the same way, whereas a
single site contributes $\Var(bq)=p(1-p)+p^2(1-\bar q^2)$ with
$1-\bar q^2=4\rho(1-\rho)=4[C_0]_{xx}$. Summing over the window gives
Eq.~\eqref{eq:C_exact_eq}, where
$4\,\mathbf v^\top C_0\mathbf v=\mathcal C_\ell(0)$,
Eq.~\eqref{eq:C0_exact}.

The transport coefficient follows from the spectrum of two consecutive
layers, which first average the occupations within each pair of sites
and then between neighboring pairs. A density modulation with wave
number $k$ is thereby multiplied by $\cos^2k$, so that the relaxation
rate per time step is $\omega_k=-\ln\cos k\simeq k^2/2$, i.e., $z=2$ and
$D=1/2$ in Eq.~\eqref{eq:omega_k}. Inserted into
Eq.~\eqref{eq:Var_finite}, this gives Eq.~\eqref{eq:Var_exact_asymp}.

The exact averages in Fig.~\ref{fig:u1} are obtained by summing
Eq.~\eqref{eq:C_exact_diff} over all pairs of time steps,
$\Vcorr=2\sum_{t<t'}C_Z(t,t')=8p^2\sum_t\mathbf w_t^\top C_0\mathbf v$,
where $\mathbf w_t=\sum_{t'>t}M_{t+1}\cdots M_{t'}\mathbf v$ obeys the
recursion $\mathbf w_t=M_{t+1}(\mathbf v+\mathbf w_{t+1})$ with
$\mathbf w_{T-1}=0$, at a cost $O(TL)$.

% [C-27Nov 5] >>> new appendix (derivation of kappa_4/T=-p^4L^7/70); needs the new reference Agranov2019
\section{Fourth cumulant of the $U(1)$ circuit from macroscopic fluctuation theory}
\label{app:mft}

Here we derive the amplitude of the fourth cumulant of
Sec.~\ref{sec:results_u1}. By Eq.~\eqref{eq:shot_removal},
$\kappa_4(S)\simeq p^4\kappa_4(Q)$ for $T\gg L^2/D$ and to leading order
in $L$, where $Q$, the record at $p=1$, is the charge of the window
summed over the $T$ time steps in the symmetric exclusion process with
transport coefficient $D$. For $T\gg L^2/D$, a nonzero value of $Q/T$
requires a density profile $\rho(x)$ that persists over the time $T$. In
macroscopic fluctuation theory~\cite{Bertini2015,Derrida2007}, a
time-independent profile without current has the probability
$\exp\!\big[-T\int_0^Ldx\,D(\partial_x\rho)^2/4\rho(1-\rho)\big]$ for the
symmetric exclusion process. Assuming that the optimal profile is time
independent, the cumulant generating function
$K_Q(h)=\ln\E\big[e^{hQ}\big]$ is
\begin{equation}
  K_Q(h)\simeq T\,\max_{\rho}\bigg[h\int_0^{L/2}\!dx\,(2\rho-1)
  -\int_0^{L}\!dx\,\frac{D\,(\partial_x\rho)^2}{4\rho(1-\rho)}\bigg],
  \label{eq:mft_var}
\end{equation}
where the maximum is taken over the profiles with $\int_0^Ldx\,\rho=L/2$.
With $\rho=(1+\sin\vartheta)/2$, the second integrand becomes
$D(\partial_x\vartheta)^2/4$. The optimal profile is antisymmetric about
the center of the chain, $\vartheta(L-x)=-\vartheta(x)$, which satisfies
the constraint. With $y=x/L$, Eq.~\eqref{eq:mft_var} takes the scaling
form
\begin{align}
  K_Q(h)&\simeq\frac{DT}{L}\,\Theta\Big(\frac{hL^2}{D}\Big),\nonumber\\
  \Theta(\mu)&=\max_{\vartheta}\int_0^{1/2}\!dy\,
  \Big[\mu\sin\vartheta-\tfrac12(\partial_y\vartheta)^2\Big],
  \label{eq:mft_theta}
\end{align}
and the optimal profile obeys the pendulum equation
\begin{equation}
  \partial_y^2\vartheta=-\mu\cos\vartheta,\qquad
  \partial_y\vartheta(0)=0,\quad \vartheta(1/2)=0.
  \label{eq:pendulum}
\end{equation}
The same equation determines the occupation-time statistics of the
exclusion process on the infinite line~\cite{Agranov2019}. Solving
Eq.~\eqref{eq:pendulum} order by order in $\mu$, with
$\vartheta=\mu\,(1/8-y^2/2)+\mathcal O(\mu^3)$, gives
\begin{equation}
  \Theta(\mu)=\frac{\mu^2}{48}-\frac{\mu^4}{13440}+\mathcal O(\mu^6),
  \label{eq:mft_series}
\end{equation}
and therefore
\begin{equation}
  \kappa_2(Q)=\frac{L^3T}{24D},\qquad
  \kappa_4(Q)=-\frac{L^7T}{560\,D^3}.
  \label{eq:mft_cumulants}
\end{equation}
For the circuit, $D=1/2$: the second cumulant reproduces
Eq.~\eqref{eq:Var_exact_asymp} at half filling,
$\Vcorr\simeq p^2L^3T/12$, and the fourth cumulant is
$\kappa_4(S)/T\simeq-p^4L^7/70$.

% [C-27Nov 5] <<< end of new appendix

\section{Weakly monitored XXZ chain at other anisotropies}
\label{app:xxz}

\begin{figure*}[t]
\centering
% [C-27Nov 13] width reduced from \textwidth so that Figs. 6 and 7 share one page
\includegraphics[width=0.9\textwidth]{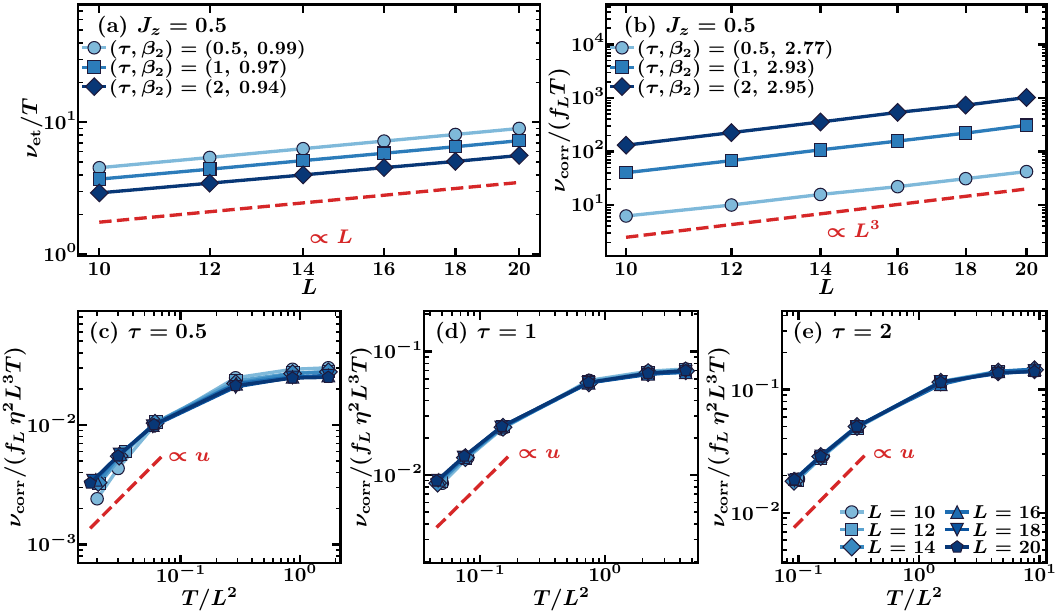}
\caption{%
  \textbf{Record statistics of the weakly monitored XXZ chain at
  $J_z=0.5$.} The panels, the rescaled axes, and all other parameters are
  the same as in Fig.~\ref{fig:xxz}. The legends in (a) and (b) give
  $(\tau,\beta_2)$, where $\beta_2$ is the exponent of a power-law fit
  $\propto L^{\beta_2}$ for $L=10$--$20$. The results are averaged
  over $\sim10^4$ trajectories.
}
\label{fig:xxz_app}
\end{figure*}

\begin{figure*}[t]
\centering
\includegraphics[width=0.9\textwidth]{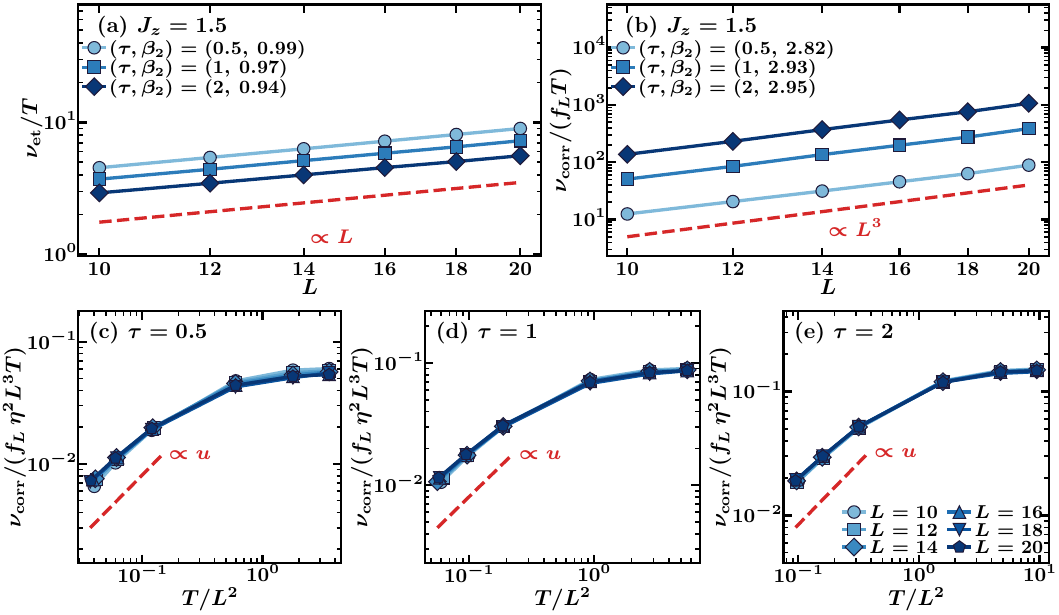}
\caption{%
  \textbf{Record statistics of the weakly monitored XXZ chain at
  $J_z=1.5$.} The panels, the rescaled axes, and all other parameters are
  the same as in Fig.~\ref{fig:xxz}. The legends in (a) and (b) give
  $(\tau,\beta_2)$, where $\beta_2$ is the exponent of a power-law fit
  $\propto L^{\beta_2}$ for $L=10$--$20$.
}
\label{fig:xxz_app2}
\end{figure*}

We repeat the analysis of Sec.~\ref{sec:results_xxz} for $J_z=0.5$,
where the unmonitored chain is ballistic, and for $J_z=1.5$, where it is
diffusive (Figs.~\ref{fig:xxz_app} and~\ref{fig:xxz_app2}).

The equal-time contribution follows Eq.~\eqref{eq:Vet_weak} and
coincides with that at $J_z=1$, since the stationary state does not
depend on the Hamiltonian. The rescaled correlation contribution
scales as $\Vcorr/(f_LT)\propto L^{2.77}$, $L^{2.93}$, and $L^{2.95}$ for
$J_z=0.5$, and as $L^{2.82}$, $L^{2.93}$, and $L^{2.96}$ for $J_z=1.5$,
for $\tau=0.5$, $1$, and $2$, respectively. Within the fit errors of
$0.02$--$0.03$, these exponents agree with those at $J_z=1$: for
$\tau=1$ and $2$, they are close to the diffusive value $3$, while
for $\tau=0.5$, the slowest mode lies inside the coherent regime,
Eq.~\eqref{eq:kl_coh}.

The anisotropy enters only through the plateau of the collapse, i.e.,
through the transport coefficient. For $\tau=0.5$, the plateau grows
strongly with $J_z$, whereas for $\tau=2$ it is nearly independent of
$J_z$ [panels (c) and (e) of Figs.~\ref{fig:xxz}, \ref{fig:xxz_app},
and~\ref{fig:xxz_app2}]. Larger $J_z$ thus
reduces $D$, most strongly for weak measurements, as expected from the
golden-rule rates, Eq.~\eqref{eq:W_discrete} (Table~\ref{tab:D}).

For both anisotropies, the record is thus consistent with diffusion
within the accessible sizes, as at the isotropic point.

% [C-27Nov 6] added \clearpage: Figs. 6 and 7 are placed before the reference list
\clearpage
% [C-27Nov 5] new entry for refs_SA_polished.bib (add the journal reference of the published version, Phys. Rev. E, 2019):
% @article{Agranov2019,
%   author = {Agranov, Tal and Krapivsky, P. L. and Meerson, Baruch},
%   title  = {Occupation time statistics of a gas of interacting diffusing particles},
%   year   = {2019},
%   eprint = {1901.00153},
%   archivePrefix = {arXiv}
% }
\bibliography{refs_SA_polished}

@article{Li2018,
  author  = {Li, Yaodong and Chen, Xiao and Fisher, Matthew P. A.},
  title   = {Quantum {Z}eno effect and the many-body entanglement transition},
  journal = {Phys. Rev. B}, volume = {98}, pages = {205136}, year = {2018},
  doi = {10.1103/PhysRevB.98.205136}}

@article{Agranov2019,
  author        = {Agranov, Tal and Krapivsky, P. L. and Meerson, Baruch},
  title         = {Occupation-time statistics of a gas of interacting diffusing particles},
  journal       = {Phys. Rev. E},
  volume        = {99},
  pages         = {052102},
  year          = {2019},
  doi           = {10.1103/PhysRevE.99.052102},
  eprint        = {1901.00153},
  archivePrefix = {arXiv}
}

@article{Skinner2019,
  author  = {Skinner, Brian and Ruhman, Jonathan and Nahum, Adam},
  title   = {Measurement-induced phase transitions in the dynamics of entanglement},
  journal = {Phys. Rev. X}, volume = {9}, pages = {031009}, year = {2019},
  doi = {10.1103/PhysRevX.9.031009}}

@article{Gullans2020,
  author  = {Gullans, Michael J. and Huse, David A.},
  title   = {Dynamical purification phase transition induced by quantum measurements},
  journal = {Phys. Rev. X}, volume = {10}, pages = {041020}, year = {2020},
  doi = {10.1103/PhysRevX.10.041020}}

@article{Gullans2020b,
  author  = {Gullans, Michael J. and Huse, David A.},
  title   = {Scalable probes of measurement-induced criticality},
  journal = {Phys. Rev. Lett.}, volume = {125}, pages = {070606}, year = {2020},
  doi = {10.1103/PhysRevLett.125.070606}}

@article{Fisher2023,
  author  = {Fisher, Matthew P. A. and Khemani, Vedika and Nahum, Adam and Vijay, Sagar},
  title   = {Random quantum circuits},
  journal = {Annu. Rev. Condens. Matter Phys.}, volume = {14}, pages = {335}, year = {2023},
  doi = {10.1146/annurev-conmatphys-031720-030658}}

@article{Agrawal2022,
  author  = {Agrawal, Utkarsh and Zabalo, Aidan and Chen, Kun and Wilson, Justin H. and Potter, Andrew C. and Pixley, J. H. and Gopalakrishnan, Sarang and Vasseur, Romain},
  title   = {Entanglement and charge-sharpening transitions in {U}(1) symmetric monitored quantum circuits},
  journal = {Phys. Rev. X}, volume = {12}, pages = {041002}, year = {2022},
  doi = {10.1103/PhysRevX.12.041002}}

@article{Barratt2022,
  author  = {Barratt, Fergus and Agrawal, Utkarsh and Gopalakrishnan, Sarang and Huse, David A. and Vasseur, Romain and Potter, Andrew C.},
  title   = {Field theory of charge sharpening in symmetric monitored quantum circuits},
  journal = {Phys. Rev. Lett.}, volume = {129}, pages = {120604}, year = {2022},
  doi = {10.1103/PhysRevLett.129.120604}}

@article{Buchhold2021,
  author  = {Buchhold, M. and Minoguchi, Y. and Altland, A. and Diehl, S.},
  title   = {Effective theory for the measurement-induced phase transition of {D}irac fermions},
  journal = {Phys. Rev. X}, volume = {11}, pages = {041004}, year = {2021},
  doi = {10.1103/PhysRevX.11.041004}}

@article{Cao2019,
  author  = {Cao, Xiangyu and Tilloy, Antoine and De Luca, Andrea},
  title   = {Entanglement in a fermion chain under continuous monitoring},
  journal = {SciPost Phys.}, volume = {7}, pages = {024}, year = {2019},
  doi = {10.21468/SciPostPhys.7.2.024}}

@article{Noel2022,
  author  = {Noel, Crystal and others},
  title   = {Measurement-induced quantum phases realized in a trapped-ion quantum computer},
  journal = {Nat. Phys.}, volume = {18}, pages = {760}, year = {2022},
  doi = {10.1038/s41567-022-01619-7}}

@article{Koh2023,
  author  = {Koh, Jin Ming and Sun, Shi-Ning and Motta, Mario and Minnich, Austin J.},
  title   = {Measurement-induced entanglement phase transition on a superconducting quantum processor with mid-circuit readout},
  journal = {Nat. Phys.}, volume = {19}, pages = {1314}, year = {2023},
  doi = {10.1038/s41567-023-02076-6}}

@article{GoogleMIPT2023,
  author  = {{Google Quantum AI and Collaborators}},
  title   = {Measurement-induced entanglement and teleportation on a noisy quantum processor},
  journal = {Nature}, volume = {622}, pages = {481}, year = {2023},
  doi = {10.1038/s41586-023-06505-7}}

@article{Dehghani2023,
  author  = {Dehghani, Hossein and Lavasani, Ali and Hafezi, Mohammad and Gullans, Michael J.},
  title   = {Neural-network decoders for measurement induced phase transitions},
  journal = {Nat. Commun.}, volume = {14}, pages = {2918}, year = {2023},
  doi = {10.1038/s41467-023-37902-1}}

@article{Huang2020,
  author  = {Huang, Hsin-Yuan and Kueng, Richard and Preskill, John},
  title   = {Predicting many properties of a quantum system from very few measurements},
  journal = {Nat. Phys.}, volume = {16}, pages = {1050}, year = {2020},
  doi = {10.1038/s41567-020-0932-7}}

@article{Levitov1993,
  author  = {Levitov, L. S. and Lesovik, G. B.},
  title   = {Charge distribution in quantum shot noise},
  journal = {JETP Lett.}, volume = {58}, pages = {230}, year = {1993}}

@article{Esposito2009,
  author  = {Esposito, Massimiliano and Harbola, Upendra and Mukamel, Shaul},
  title   = {Nonequilibrium fluctuations, fluctuation theorems, and counting statistics in quantum systems},
  journal = {Rev. Mod. Phys.}, volume = {81}, pages = {1665}, year = {2009},
  doi = {10.1103/RevModPhys.81.1665}}

@article{Garrahan2010,
  author  = {Garrahan, Juan P. and Lesanovsky, Igor},
  title   = {Thermodynamics of quantum jump trajectories},
  journal = {Phys. Rev. Lett.}, volume = {104}, pages = {160601}, year = {2010},
  doi = {10.1103/PhysRevLett.104.160601}}

@article{Landi2024,
  author  = {Landi, Gabriel T. and Kewming, Michael J. and Mitchison, Mark T. and Potts, Patrick P.},
  title   = {Current fluctuations in open quantum systems: Bridging the gap between quantum continuous measurements and full counting statistics},
  journal = {PRX Quantum}, volume = {5}, pages = {020201}, year = {2024},
  doi = {10.1103/PRXQuantum.5.020201}}

@article{KPZ1986,
  author  = {Kardar, Mehran and Parisi, Giorgio and Zhang, Yi-Cheng},
  title   = {Dynamic scaling of growing interfaces},
  journal = {Phys. Rev. Lett.}, volume = {56}, pages = {889}, year = {1986},
  doi = {10.1103/PhysRevLett.56.889}}

@article{Spohn2014,
  author  = {Spohn, Herbert},
  title   = {Nonlinear fluctuating hydrodynamics for anharmonic chains},
  journal = {J. Stat. Phys.}, volume = {154}, pages = {1191}, year = {2014},
  doi = {10.1007/s10955-014-0933-y}}

@article{Bertini2015,
  author  = {Bertini, Lorenzo and De Sole, Alberto and Gabrielli, Davide and Jona-Lasinio, Giovanni and Landim, Claudio},
  title   = {Macroscopic fluctuation theory},
  journal = {Rev. Mod. Phys.}, volume = {87}, pages = {593}, year = {2015},
  doi = {10.1103/RevModPhys.87.593}}

@article{Derrida2007,
  author  = {Derrida, Bernard},
  title   = {Non-equilibrium steady states: fluctuations and large deviations of the density and of the current},
  journal = {J. Stat. Mech.}, pages = {P07023}, year = {2007},volume={2007},
  doi = {10.1088/1742-5468/2007/07/P07023}}

@article{Nakajima1958,
  author  = {Nakajima, Sadao},
  title   = {On quantum theory of transport phenomena: Steady diffusion},
  journal = {Prog. Theor. Phys.}, volume = {20}, pages = {948}, year = {1958},
  doi = {10.1143/PTP.20.948}}

@article{Zwanzig1960,
  author  = {Zwanzig, Robert},
  title   = {Ensemble method in the theory of irreversibility},
  journal = {J. Chem. Phys.}, volume = {33}, pages = {1338}, year = {1960},
  doi = {10.1063/1.1731409}}

@article{Kessler2012,
  author  = {Kessler, E. M.},
  title   = {Generalized {S}chrieffer-{W}olff formalism for dissipative systems},
  journal = {Phys. Rev. A}, volume = {86}, pages = {012126}, year = {2012},
  doi = {10.1103/PhysRevA.86.012126}}

@book{Breuer2002,
  author    = {Breuer, Heinz-Peter and Petruccione, Francesco},
  title     = {The Theory of Open Quantum Systems},
  publisher = {Oxford University Press}, address = {Oxford}, year = {2002}}

@book{DaleyVereJones2003,
  author    = {Daley, D. J. and Vere-Jones, D.},
  title     = {An Introduction to the Theory of Point Processes, Vol. I},
  publisher = {Springer}, address = {New York}, edition = {2nd}, year = {2003},
  doi = {10.1007/b97277}}

@article{Doerstel2026,
  author  = {D\"orstel, T. and Iadecola, T. and Wilson, J. H. and Buchhold, M.},
  title   = {Frustration-free control and absorbing-state transport in entangled state preparation},
  journal = {Phys. Rev. Lett.}, volume = {136}, pages = {120603}, year = {2026},
  doi = {10.1103/zp25-ppgk}}

@article{Klocke2024,
  author  = {Klocke, K. and Moore, J. E. and Buchhold, M.},
  title   = {Power-law entanglement and {H}ilbert space fragmentation in nonreciprocal quantum circuits},
  journal = {Phys. Rev. Lett.}, volume = {133}, pages = {070401}, year = {2024},
  doi = {10.1103/PhysRevLett.133.070401}}

@article{Chahine2025,
  author  = {Chahine, K. and Buchhold, M.},
  title   = {Spectral transitions of the entanglement {H}amiltonian in monitored free fermions},
  journal = {Phys. Rev. B}, volume = {112}, pages = {214309}, year = {2025},
  doi = {10.1103/c954-z1pv}}

@article{Li2019,
  author  = {Li, Yaodong and Chen, Xiao and Fisher, Matthew P. A.},
  title   = {Measurement-driven entanglement transition in hybrid quantum circuits},
  journal = {Phys. Rev. B}, volume = {100}, pages = {134306}, year = {2019},
  doi = {10.1103/PhysRevB.100.134306}}

@article{Bao2020,
  author  = {Bao, Yimu and Choi, Soonwon and Altman, Ehud},
  title   = {Theory of the phase transition in random unitary circuits with measurements},
  journal = {Phys. Rev. B}, volume = {101}, pages = {104301}, year = {2020},
  doi = {10.1103/PhysRevB.101.104301}}

@article{Jian2020,
  author  = {Jian, Chao-Ming and You, Yi-Zhuang and Vasseur, Romain and Ludwig, Andreas W. W.},
  title   = {Measurement-induced criticality in random quantum circuits},
  journal = {Phys. Rev. B}, volume = {101}, pages = {104302}, year = {2020},
  doi = {10.1103/PhysRevB.101.104302}}

@article{Nahum2021,
  author  = {Nahum, Adam and Roy, Sthitadhi and Skinner, Brian and Ruhman, Jonathan},
  title   = {Measurement and entanglement phase transitions in all-to-all quantum circuits, on quantum trees, and in {L}andau-{G}insburg theory},
  journal = {PRX Quantum}, volume = {2}, pages = {010352}, year = {2021},
  doi = {10.1103/PRXQuantum.2.010352}}

@article{Barratt2022b,
  author  = {Barratt, Fergus and Agrawal, Utkarsh and Potter, Andrew C. and Gopalakrishnan, Sarang and Vasseur, Romain},
  title   = {Transitions in the learnability of global charges from local measurements},
  journal = {Phys. Rev. Lett.}, volume = {129}, pages = {200602}, year = {2022},
  doi = {10.1103/PhysRevLett.129.200602}}

@article{Singh2021,
  author  = {Singh, Hansveer and Ware, Brayden A. and Vasseur, Romain and Friedman, Aaron J.},
  title   = {Subdiffusion and many-body quantum chaos with kinetic constraints},
  journal = {Phys. Rev. Lett.}, volume = {127}, pages = {230602}, year = {2021},
  doi = {10.1103/PhysRevLett.127.230602}}

@article{McCarthy2025,
  author  = {McCarthy, Catherine and Singh, Hansveer and Gopalakrishnan, Sarang and Vasseur, Romain},
  title   = {Subdiffusive transport in the {F}redkin dynamical universality class},
  journal = {Phys. Rev. B}, volume = {111}, pages = {184317}, year = {2025},
  doi = {10.1103/PhysRevB.111.184317}}

@article{Yamamoto2025,
  title = {Measurement-Induced Crossover of Quantum Jump Statistics in Postselection-Free Many-Body Dynamics},
  author = {Yamamoto, Kazuki and Hamazaki, Ryusuke},
  journal = {Phys. Rev. Lett.},
  volume = {137},
  issue = {4},
  pages = {040402},
  numpages = {11},
  year = {2026},
  month = {Jul},
  publisher = {American Physical Society},
  doi = {10.1103/wv5b-r6sb},
  url = {https://link.aps.org/doi/10.1103/wv5b-r6sb}
}

@article{Ljubotina2019,
  author  = {Ljubotina, Marko and \v{Z}nidari\v{c}, Marko and Prosen, Toma\v{z}},
  title   = {{K}ardar-{P}arisi-{Z}hang physics in the quantum {H}eisenberg magnet},
  journal = {Phys. Rev. Lett.}, volume = {122}, pages = {210602}, year = {2019},
  doi = {10.1103/PhysRevLett.122.210602}}

@article{Bertini2021,
  author  = {Bertini, Bruno and Heidrich-Meisner, Fabian and Karrasch, Christoph and Prosen, Toma\v{z} and Steinigeweg, Robin and \v{Z}nidari\v{c}, Marko},
  title   = {Finite-temperature transport in one-dimensional quantum lattice models},
  journal = {Rev. Mod. Phys.}, volume = {93}, pages = {025003}, year = {2021},
  doi = {10.1103/RevModPhys.93.025003}}

@article{Gopalakrishnan2025MFH,
  title = {Monitored Fluctuating Hydrodynamics},
  author = {Gopalakrishnan, Sarang and McCulloch, Ewan and Vasseur, Romain},
  journal = {Phys. Rev. X},
  volume = {16},
  issue = {1},
  pages = {011024},
  numpages = {17},
  year = {2026},
  month = {Feb},
  publisher = {American Physical Society},
  doi = {10.1103/295c-lj1w},
  url = {https://link.aps.org/doi/10.1103/295c-lj1w}
}

@article{Cech2025,
  title = {Revealing emergent many-body phenomena by analyzing large-scale space-time records of monitored quantum systems},
  author = {Cech, Marcel and De Fazio, Cecilia and Cea, Mar{\'{\i}}a and Ba{\~n}uls, Mari Carmen and Lesanovsky, Igor and Carollo, Federico},
  journal = {Phys. Rev. A},
  volume = {113},
  issue = {6},
  pages = {L060201},
  numpages = {8},
  year = {2026},
  month = {Jun},
  publisher = {American Physical Society},
  doi = {10.1103/flpc-1sls},
  url = {https://link.aps.org/doi/10.1103/flpc-1sls}
}

@article{Yamamoto2026WTD,
  doi = {10.1088/2058-9565/ae9183},
url = {https://doi.org/10.1088/2058-9565/ae9183},
year = {2026},
month = {aug},
publisher = {IOP Publishing},
volume = {11},
number = {4},
pages = {045007},
author = {Yamamoto, Kazuki and Hamazaki, Ryusuke},
title = {Anomalous waiting-time distributions in postselection-free quantum many-body dynamics under continuous monitoring},
journal = {Quantum Science and Technology},

}

@article{Agrawal2024,
  author  = {Agrawal, Utkarsh and Lopez-Piqueres, Javier and Vasseur, Romain and Gopalakrishnan, Sarang and Potter, Andrew C.},
  title   = {Observing quantum measurement collapse as a learnability phase transition},
  journal = {Phys. Rev. X}, volume = {14}, pages = {041012}, year = {2024},
  doi = {10.1103/PhysRevX.14.041012}}

@article{Rosenberg2024,
  author  = {Rosenberg, Eliott and Andersen, Trond I. and others},
  title   = {Dynamics of magnetization at infinite temperature in a {H}eisenberg spin chain},
  journal = {Science}, volume = {384}, pages = {48}, year = {2024},
  doi = {10.1126/science.adi7877},
  eprint = {2306.09333}, archivePrefix = {arXiv}, url = {https://arxiv.org/abs/2306.09333}}

@article{Wei2022,
  author  = {Wei, David and others},
  title   = {Quantum gas microscopy of {K}ardar-{P}arisi-{Z}hang superdiffusion},
  journal = {Science}, volume = {376}, pages = {716}, year = {2022},
  doi = {10.1126/science.abk2397},
  eprint = {2107.00038}, archivePrefix = {arXiv}, url = {https://arxiv.org/abs/2107.00038}}

@misc{Yamamoto2026Exact,
  author  = {Yamamoto, Kazuki and Ishiyama, Taiki and Matsubara, Toranosuke and Fujimoto, Kazuya and Sasamoto, Tomohiro and Hamazaki, Ryusuke},
  title   = {Exact Dynamic Scaling of Quantum Jump Statistics in Monitored Many-Body Systems},
  year = {2026},
  eprint = {2611.22029}, archivePrefix = {arXiv}, url = {https://arxiv.org/abs/2611.22029}}

@article{Alberton2021,
  author  = {Alberton, O. and Buchhold, M. and Diehl, S.},
  title   = {Entanglement transition in a monitored free-fermion chain: From extended criticality to area law},
  journal = {Phys. Rev. Lett.}, volume = {126}, pages = {170602}, year = {2021},
  doi = {10.1103/PhysRevLett.126.170602}}

@article{Mueller2022,
  author  = {M\"uller, T. and Diehl, S. and Buchhold, M.},
  title   = {Measurement-induced dark state phase transitions in long-ranged fermion systems},
  journal = {Phys. Rev. Lett.}, volume = {128}, pages = {010605}, year = {2022},
  doi = {10.1103/PhysRevLett.128.010605}}

@article{Sieberer2025,
  author  = {Sieberer, L. M. and Buchhold, M. and Marino, J. and Diehl, S.},
  title   = {Universality in driven open quantum matter},
  journal = {Rev. Mod. Phys.}, volume = {97}, pages = {025004}, year = {2025},
  doi = {10.1103/RevModPhys.97.025004}}

@article{LeGal2024,
  author  = {Le Gal, Y. and Turkeshi, X. and Schir\`o, M.},
  title   = {Entanglement dynamics in monitored systems and the role of quantum jumps},
  journal = {PRX Quantum}, volume = {5}, pages = {030329}, year = {2024},
  doi = {10.1103/PRXQuantum.5.030329}}

@article{Passarelli2024,
  author  = {Passarelli, G. and Turkeshi, X. and Russomanno, A. and Lucignano, P. and Schir\`o, M. and Fazio, R.},
  title   = {Many-body dynamics in monitored atomic gases without postselection barrier},
  journal = {Phys. Rev. Lett.}, volume = {132}, pages = {163401}, year = {2024},
  doi = {10.1103/PhysRevLett.132.163401}}

@article{Cai2013,
  author  = {Cai, Z. and Barthel, T.},
  title   = {Algebraic versus exponential decoherence in dissipative many-particle systems},
  journal = {Phys. Rev. Lett.}, volume = {111}, pages = {150403}, year = {2013},
  doi = {10.1103/PhysRevLett.111.150403}}

@article{Eisler2011,
  author  = {Eisler, V.},
  title   = {Crossover between ballistic and diffusive transport: the quantum exclusion process},
  journal = {J. Stat. Mech.}, volume = {2011}, pages = {P06007}, year = {2011},
  doi = {10.1088/1742-5468/2011/06/P06007}}

@article{Medvedyeva2016,
  author  = {Medvedyeva, M. V. and Essler, F. H. L. and Prosen, T.},
  title   = {Exact {B}ethe ansatz spectrum of a tight-binding chain with dephasing noise},
  journal = {Phys. Rev. Lett.}, volume = {117}, pages = {137202}, year = {2016},
  doi = {10.1103/PhysRevLett.117.137202}}

@article{Znidaric2014,
  author  = {\v{Z}nidari\v{c}, M.},
  title   = {Large-deviation statistics of a diffusive quantum spin chain and the additivity principle},
  journal = {Phys. Rev. E}, volume = {89}, pages = {042140}, year = {2014},
  doi = {10.1103/PhysRevE.89.042140}}

@article{Znidaric2015,
  author  = {\v{Z}nidari\v{c}, M.},
  title   = {Relaxation times of dissipative many-body quantum systems},
  journal = {Phys. Rev. E}, volume = {92}, pages = {042143}, year = {2015},
  doi = {10.1103/PhysRevE.92.042143}}

@misc{Ishiyama2025,
  author  = {Ishiyama, T. and Fujimoto, K. and Sasamoto, T.},
  title   = {Exact current fluctuations in a tight-binding chain with dephasing noise},
  year = {2025},
  eprint = {2504.06989}, archivePrefix = {arXiv}, url = {https://arxiv.org/abs/2504.06989}}

@article{Cech2025PRL,
  author  = {Cech, M. and Cea, M. and Ba\~nuls, M. C. and Lesanovsky, I. and Carollo, F.},
  title   = {Space-time correlations in monitored kinetically constrained discrete-time quantum dynamics},
  journal = {Phys. Rev. Lett.}, volume = {134}, pages = {230403}, year = {2025},
  doi = {10.1103/PhysRevLett.134.230403}}

@article{Ippoliti2021,
  author  = {Ippoliti, M. and Khemani, V.},
  title   = {Postselection-free entanglement dynamics via spacetime duality},
  journal = {Phys. Rev. Lett.}, volume = {126}, pages = {060501}, year = {2021},
  doi = {10.1103/PhysRevLett.126.060501}}

@article{Li2023,
  author  = {Li, Y. and Zou, Y. and Glorioso, P. and Altman, E. and Fisher, M. P. A.},
  title   = {Cross entropy benchmark for measurement-induced phase transitions},
  journal = {Phys. Rev. Lett.}, volume = {130}, pages = {220404}, year = {2023},
  doi = {10.1103/PhysRevLett.130.220404}}

@article{Garratt2024,
  author  = {Garratt, S. J. and Altman, E.},
  title   = {Probing postmeasurement entanglement without postselection},
  journal = {PRX Quantum}, volume = {5}, pages = {030311}, year = {2024},
  doi = {10.1103/PRXQuantum.5.030311}}

@article{McGinley2024,
  author  = {McGinley, M.},
  title   = {Postselection-free learning of measurement-induced quantum dynamics},
  journal = {PRX Quantum}, volume = {5}, pages = {020347}, year = {2024},
  doi = {10.1103/PRXQuantum.5.020347}}

@article{Takeuchi2025,
  author  = {Takeuchi, K. A. and Takasan, K. and Busani, O. and Ferrari, P. L. and Vasseur, R. and De Nardis, J.},
  title   = {Partial yet definite emergence of the {K}ardar-{P}arisi-{Z}hang class in isotropic spin chains},
  journal = {Phys. Rev. Lett.}, volume = {134}, pages = {097104}, year = {2025},
  doi = {10.1103/PhysRevLett.134.097104}}

@article{Sierant2022,
  author  = {Sierant, P. and Zakrzewski, J.},
  title   = {Challenges to observation of many-body localization},
  journal = {Phys. Rev. B}, volume = {105}, pages = {224203}, year = {2022},
  doi = {10.1103/PhysRevB.105.224203}}

@article{Sierant2025,
  author  = {Sierant, P. and Lewenstein, M. and Scardicchio, A. and Vidmar, L. and Zakrzewski, J.},
  title   = {Many-body localization in the age of classical computing},
  journal = {Rep. Prog. Phys.}, volume = {88}, pages = {026502}, year = {2025},
  doi = {10.1088/1361-6633/ad9756}}

@unpublished{ChahineInPrep,
  author = {Chahine, K. and Weiss, P. and Z\"undel, M. and Minoguchi, Y. and Buchhold, M.},
  note   = {in preparation}}

@misc{Chahine2026,
  author = {Chahine, K. and Siegl, M. and Buchhold, M.},
  title  = {Independent density and coherence skin effects in adaptive fermion circuits},
  year = {2026},
  eprint = {2609.36017}, archivePrefix = {arXiv}, url = {https://arxiv.org/abs/2609.36017}}

@misc{Doerstel2026FirstPassage,
  author = {D{\"o}rstel, T. and Lang, T. C. and Iadecola, T. and Wilson, J. H. and Buchhold, M.},
  title  = {Frustration-free control for quantum-state preparation: an exact first-passage theory},
  year = {2026},
  eprint = {2611.13094}, archivePrefix = {arXiv}, url = {https://arxiv.org/abs/2611.13094}}

@article{Sierant2023,
  author  = {Sierant, P. and Turkeshi, X.},
  title   = {Controlling entanglement at absorbing state phase transitions in random circuits},
  journal = {Phys. Rev. Lett.}, volume = {130}, pages = {120402}, year = {2023},
  doi = {10.1103/PhysRevLett.130.120402}}

@misc{Buchhold2022,
  author = {Buchhold, M. and M{\"u}ller, T. and Diehl, S.},
  title  = {Revealing measurement-induced phase transitions by pre-selection},
  year = {2022},
  eprint = {2208.10506}, archivePrefix = {arXiv}, url = {https://arxiv.org/abs/2208.10506}}

@article{Murciano2023,
  author  = {Murciano, S. and Sala, P. and Liu, Y. and Mong, R. S. K. and Alicea, J.},
  title   = {Measurement-altered {I}sing quantum criticality},
  journal = {Phys. Rev. X}, volume = {13}, pages = {041042}, year = {2023},
  doi = {10.1103/PhysRevX.13.041042}}

@misc{Naus2025,
  author = {Naus, S. and Liu, Y. and Murciano, S. and Sala, P. and Endres, M. and Alicea, J.},
  title  = {Practical roadmap to measurement-altered criticality in {R}ydberg arrays},
  year = {2025},
  eprint = {2506.21963}, archivePrefix = {arXiv}, url = {https://arxiv.org/abs/2506.21963}}

@misc{Khanna2026,
  author = {Khanna, K. and Murciano, S. and Vasseur, R.},
  title  = {Theory of measurement-altered criticality},
  year = {2026},
  eprint = {2608.05289}, archivePrefix = {arXiv}, url = {https://arxiv.org/abs/2608.05289}}

@misc{Das2024,
  author = {Das, P. and Banerjee, S.},
  title  = {Inverse superconductor-insulator transition in weakly monitored {J}osephson junction arrays},
  year = {2024},
  doi = {10.1103/8cv5-dcwc},
  eprint = {2412.04556}, archivePrefix = {arXiv}, url = {https://arxiv.org/abs/2412.04556}}

@misc{Feldmeier2026,
  author = {Feldmeier, J. and Liu, Y.-J. and Lukin, M. D. and Choi, S.},
  title  = {Digital dissipative state preparation for frustration-free gapless quantum systems},
  year = {2026},
  doi = {10.1103/bpc2-zlx5},
  eprint = {2603.10119}, archivePrefix = {arXiv}, url = {https://arxiv.org/abs/2603.10119}}

@article{friedman2023,
  author  = {Friedman, A. J. and Hart, O. and Nandkishore, R.},
  title   = {Measurement-induced phases of matter require feedback},
  journal = {PRX Quantum},
  volume  = {4},
  pages   = {040309},
  year    = {2023},
  doi     = {10.1103/PRXQuantum.4.040309}
}

@article{lemaire2024,
  author  = {LeMaire, C. and Allocca, A. A. and Pixley, J. H. and Iadecola, T. and Wilson, J. H.},
  title   = {Separate measurement- and feedback-driven entanglement transitions in the stochastic control of chaos},
  journal = {Phys. Rev. B},
  volume  = {110},
  pages   = {014310},
  year    = {2024},
  doi     = {10.1103/PhysRevB.110.014310}
}

@misc{Gunawardana2026,
  author = {Gunawardana, K. G. S. H. and Moghaddam, A. G. and Ojanen, T.},
  title  = {Postselection-free ballistic-diffusive transition in monitored spin chains},
  year = {2026},
  eprint = {2605.27350}, archivePrefix = {arXiv}, url = {https://arxiv.org/abs/2605.27350}}

@misc{Zenodo2026data,
  author       = {Aditya, Sreemayee and Chahine, Karim and Buchhold, Michael},
  title        = {{Dataset for ``Hydrodynamics of measurement records''}},
  year         = {2026},
  howpublished = {Zenodo},
  note         = {\href{https://doi.org/10.5281/zenodo.24658708}{doi:10.5281/zenodo.24658708}}
}

\end{document}